\documentclass[a4paper,11pt]{article}

\usepackage{Packages/math}
\usepackage{Packages/page_style}

\title{On the Gutzwiller mean-field functional for the Bose--Hubbard model I: ground states}

\author{
Shahnaz Farhat\thanks{Department of Mathematics, University of Tübingen, Auf der Morgenstelle 10, 72076 Tübingen, Germany. Email: \nolinkurl{shahnaz.farhat@uni-tuebingen.de}},
Marius Lemm\thanks{Department of Mathematics, University of Tübingen, Auf der Morgenstelle 10, 72076 Tübingen, Germany. Email: \nolinkurl{marius.lemm@uni-tuebingen.de}}, 
Denis Périce\thanks{Institut Camille Jordan, Université Claude Bernard Lyon 1, France. Email: \nolinkurl{perice@math.univ-lyon1.fr}, corresponding author.},
Sören Petrat\thanks{School of Science, Constructor University Bremen, Campus Ring 1, 28759 Bremen, Germany. Email: \nolinkurl{spetrat@constructor.university}}
}

\begin{document}

    \maketitle
    \vspace{0pt plus 1fill minus 1cm}
    \begin{abstract}
      The Bose–Hubbard model is a paradigm for the transition between the Mott insulating and superfluid phases. Its mean-field description (the nonlinear Gutzwiller functional) is empirically highly accurate for numerical calculations of the phase boundaries and was also recently rigorously shown to arise in the large-degree regime. Here, we provide a comprehensive analysis of the Gutzwiller functional. Our main result is the uniqueness of the minimizer modulo the natural symmetries of the functional. To prove this, we sidestep the non-convexity of the Gutzwiller functional by establishing the strict monotonicity of a suitable susceptibility from a Griffiths-type bosonic correlation inequality.

      As an application, we provide the first rigorous proof of a phase transition between the Mott insulating and superfluid phases in the Gutzwiller functional. We also study the minimizers in different asymptotic regimes of the phase diagram. For example, we show that in the large-hopping superfluid regime the minimizers converge to coherent states. We supplement our rigorous results with numerical illustrations. We study the analogous problem at positive temperature in a follow-up paper (Part~II).
    \end{abstract}
    \vspace{0pt plus 1fill minus 1cm}
    \tableofcontents
    \newpage
    \section*{Declarations}
    \addcontentsline{toc}{section}{Declarations}

    \paragraph{AI statement.}AI agents Astra (GPT-6) and Sol (GPT-5 and GPT-6) contributed to the literature search, manuscript drafting and revision. AI agents where also used for the development of the Python and Lean code. Their main mathematical contribution was the argument in the proof of Lemma~\ref{lem:ground-susceptibility-decay} establishing the strict decrease of the susceptibility (while the main idea of using a Griffith-type inequality to prove strict decrease was conceived by the authors). The AI-generated arguments were carefully reviewed and rewritten by the authors. The authors maintain full responsibility for the present text and its mathematical content.

    \paragraph{Code availability.} The associated GitHub repository~\cite{source-code} contains
    \begin{itemize}
      \item \texttt{/LEAN}: Lean formalization of our main results, Theorem~\ref{thm:ground-uniqueness} and Proposition~\ref{prop:superfluid-ground-limits}.\\ See \texttt{LEAN/README.md} in that repository for instructions on running the code.
      \item \texttt{/NUMERICS}: Python project with the mean-field ground-state solver and plotting code used to generate the numerical figures.\\ See \texttt{NUMERICS/README.md} in that repository for instructions on running the code.
      \item \texttt{/TEX}: \LaTeX~source code for the present paper.
    \end{itemize}
    We also provide an \href{https://denis-perice.github.io/doc_publications/Gutzwiller_functional_phase_diagram_explorer/phase-diagram.html}{interactive online phase diagram explorer} \cite{explorer}.

    \paragraph{Funding and acknowledgments.}S. Farhat, D. Périce, and S. Petrat acknowledge funding by the Deutsche Forschungsgemeinschaft (DFG, German Research Foundation) -- project numbers 505496137 and 512258249. S.~Farhat also acknowledges  funding by  the Deutsche Forschungsgemeinschaft through CRC/TRR 352. M.~Lemm acknowledges funding by the Deutsche Forschungsgemeinschaft (DFG, German Research Foundation) through the grants TRR 352 -- Project-ID 470903074 and FOR 5413 -- Project-ID 465199066, as well as by the European Union through ERC Starting Grant MathQuantProp, Grant Agreement 101163620. \footnote{Views and opinions expressed are, however, those of the authors only and do not necessarily reflect those of the European Union or the European Research Council Executive Agency. Neither the European Union nor the granting authority can be held responsible for them.} The authors would like to thank Jean-Bernard Bru for helpful discussions.
    
    \paragraph{Data availability.} No datasets were generated or analyzed during the current study.

    \paragraph{Conflict of interest.} The authors have no competing interests to declare that are relevant to the content of this article.

    \section{Introduction}

    The Bose--Hubbard Hamiltonian describes the competition between hopping and repulsive on-site interactions in a bosonic system. It reads
    \begin{align}\label{eq:bose-hubbard}
        H_{\mathrm{BH}} \coloneq - J \sum_{\langle x, y \rangle} \prth{a_x^* a_y + a_y^* a_x}
        + (J - \mu) \sum_{x} \mathcal{N}_x
        + \frac{U}{2} \sum_{x} \mathcal{N}_x (\mathcal{N}_x - 1),
    \end{align}
    with hopping amplitude $J\in\mbR$, chemical potential $\mu\in\mbR$, and coupling constant $U\in\mbR$, where $\langle x,y\rangle$ denotes nearest neighbors. $H_{\mathrm{BH}}$ acts on the bosonic Fock space over the lattice.
    It is widely expected that this Hamiltonian exhibits a quantum phase transition in its ground state: for large $J/U$, one expects a superfluid phase, while for small $J/U$ and non-integer $\mu/U$, one expects a Mott insulator phase characterized by vanishing compressibility (i.e., $\braket{\mcN_x}$ is locally constant as a function of $\mu$). At $J=0$ the sites decouple, while at $U=0$ and $\mu \le 0$ the Hamiltonian is diagonal in the occupation basis of the one-particle hopping modes. The corresponding ground states corroborate the phase transition expectations. Away from these axes, the model is strongly interacting and little is known rigorously about its phase transitions. Rigorous results have been obtained for related hard-core models \cite{AizenmanEtAl2004,FernandezFrohlichUeltschi2006}.
    
    The Bose--Hubbard Hamiltonian has been an early target of quantum simulation via ultracold atoms in optical lattices starting with \cite{Jaksch1998} and reviewed in \cite{bloch2008many}. In particular, Greiner et al.\ \cite{Greiner2002} first observed the superfluid--Mott-insulator transition experimentally over 20 years ago.
    With the advent of quantum information, Bose--Hubbard systems are now extensively used to probe other highly correlated many-body phenomena \cite{Wei2023BraneParity,Karamlou2024ProbingEntanglement,Weckesser2025RydbergDressed}.
   
    In this paper, we study the mean-field approximation of $H_{\mathrm{BH}}$, obtained by averaging the kinetic term over neighboring lattice sites. This is known as the \textit{nonlinear Gutzwiller functional}, and we adopt this terminology here as well. It is closely related to dynamical mean-field theory (DMFT) \cite{ByczukVollhardt2008,Anders2011}. Importantly, the Gutzwiller functional does \textit{not} arise from $\frac{1}{N}$ scaling of the interaction. Consequently, it is \textit{strongly interacting} and rich enough to exhibit a transition between Mott insulating and superfluid states \cite{PhysRevB.40.546,Rokhsar_Kotliar_1991,vanOosten2001}.

    The main motivation for this paper comes from the rigorous derivation of the Gutzwiller mean-field description in \cite{Dynamics_2025,GS_2026}. The first work derives mean-field dynamics in high dimensions. More relevant here is \cite{GS_2026}, which proves the convergence of the many-body ground-state energy per site to the minimum of the Gutzwiller functional as the coordination number tends to infinity, which can be physically realized in $\mathbb Z^3$ with increasing hopping range. In both limits, the hopping is averaged over neighboring sites and the on-site interaction is retained. For this scaling, the hopping amplitude in \eqref{eq:bose-hubbard} is normalized to $J/d$ on a regular graph of degree $d$.
    Understanding the minimizers of the resulting Gutzwiller functional, and in particular their uniqueness and phase structure, is therefore a natural next question that directly connects back to the many-body problem via \cite{GS_2026}. Although this approximation reduces the problem to a single site, the resulting variational problem remains nonlinear, non-convex, and infinite-dimensional. Numerically, its minimizers can be computed in a truncated occupation basis, e.g., by iterating the self-consistency condition on the order parameter~\cite{SKPR93}, but such computations do not show that the solution found is the unique global minimizer.

    A key challenge in the analysis of non-convex nonlinear variational problems is uniqueness of the minimizer modulo symmetries. This was also highlighted as a key open problem in the paper by Bru and Dorlas on the Gutzwiller functional \cite{BD03} (see also \cite{AdamsDorlas2007} for a $C^*$-algebraic analog) which served as inspiration for our work. Beyond convexity, there are simply few general techniques available to achieve uniqueness. For instance, uniqueness of Hartree ground states remains open for general interactions \cite[Problem~3]{FrohlichLenzmann2004Hartree}. Related uniqueness results have been obtained in special cases, for example for boson stars at small mass \cite{GuoZeng2020LiebYau} and for Gross--Pitaevskii minimizers at large prescribed momentum \cite{ChironPacherie2023TwoVortex}.

    As our main result, \textit{we prove uniqueness of the minimizer modulo symmetries}. Our approach starts by using a Legendre transform to linearize the dependence of the Gutzwiller functional on the order parameter at the cost of an additional minimization. We note that a similar argument was recently employed in a different nonlinear functional relevant to the BCS theory of superconductivity by the second author and Roos \cite{lemm2026first}. Combining the Legendre transformation with standard Perron--Frobenius arguments reduces the problem to uniqueness of the optimal order parameter. We obtain this from monotonicity of the susceptibility as a function of source strength. This monotonicity follows from a strict bosonic analog of a Griffiths correlation inequality which we obtain from a refinement of beautiful arguments by Miyao \cite{MiyaoGriffiths}.
    
    As an application, we can use uniqueness to enable non-degenerate perturbation theory around the Mott phase, in which the model is solvable, to rigorously determine the Mott--superfluid phase boundary and the phase diagram. Thus uniqueness is a central result that is both analytically challenging and physically impactful in the study of the Gutzwiller functional. Convergence of the fixed-point iteration on the order parameter from every positive initial value follows and provides justification for standard numerical schemes. We also study the shape of mean-field minimizers in different asymptotic regimes. In particular, we show that at large hopping $J$ and $\mu=\rho$, minimizers are approximately given by coherent states, which provides a more concrete manifestation of superfluidity beyond the non-vanishing order parameter.
    
\subsection{The Gutzwiller mean-field theory}\label{ssec:model}
    
    Let us set up the Gutzwiller mean-field model in detail. We work on the one-site bosonic Fock space $\ell^2 \coloneq L^2(\mbN,\mbC)$ with counting measure, where $\mbN\coloneq\{0,1,\ldots\}$, with number basis $(\ket{n} \coloneq (\delta_{nm})_{m\in\mbN})_{n\in\mbN}$ and scalar product linear in its second argument. The standard annihilation and creation operators, defined by
    \begin{align*}
        &a \ket{0} \coloneq 0, \qquad \forall n \in \mbN \setminus  \{0\},\ a \ket{n} \coloneq \sqrt{n}\,\ket{n-1}, \\
        &\forall n \in \mbN,\ a^* \ket{n} \coloneq \sqrt{n+1}\,\ket{n+1},
    \end{align*}
    satisfy the CCR $[a,a^*]=1$ and $[a,a]=0=[a^*,a^*]$. The particle number operator is
    \begin{align*}
        \mathcal{N} \coloneq a^* a,
    \end{align*}
    with
    \begin{align*}
        \mcD(\mcN^k) \coloneq \sett{\varphi \eqcolon \sum_{n\in\mbN}\varphi_n\ket{n}\in\ell^2 : \sum_{n\in\mbN}n^{2k}\abs{\varphi_n}^2<\infty},
        \qquad k\ge 0.
    \end{align*}
    The normalized form domain of the mean-field energy defined below in \eqref{eq:model-functional} is
    \begin{align*}
        \mcD \coloneq \sett{\varphi\in\mcD(\mcN) : \norm{\varphi}_{\ell^2}=1}.
    \end{align*}
    For $\varphi \in \mcD$, the order parameter is $\alpha_\varphi\coloneq\scp{\varphi}{a\varphi}\in\mbC$. To simplify the notation, we fix the interaction strength $U=1$ or, in other words, use the on-site repulsion as the unit of energy. For hopping $J>0$ and chemical potential $\mu\in\mbR$, set
    \begin{align}\label{eq:convention}
        V(n)\coloneq (J-\mu)n+\tfrac12 n(n-1),\qquad n\in\mbN.
    \end{align}
    For $x\in\mbR$, write $x_+\coloneq\max\{x,0\}$ for the positive part, $\ceil{x}$ for the ceiling, and $\floor{x}$ for the floor. Set
    \begin{align}\label{eq:bosons-number}
        n_0\coloneq\ceil{\mu-J}_+.
    \end{align}
    If $\mu-J\notin\mbN$, then $n_0$ is the unique minimizer of $V$. If $\mu-J\in\mbN$, then only $n_0$ and $n_0+1$ minimize $V$.
    
    The mean-field Hamiltonian is 
    \begin{align*}
        h(\varphi) \coloneq V(\mcN)+J\prth{\abs{\alpha_\varphi}^2-\alpha_\varphi a^*-\overline{\alpha_\varphi}a},\qquad \varphi \in \mcD.
    \end{align*}
    It acts nonlinearly on states through the state dependence of the order parameter. The dependence on the state through $\alpha_\varphi$ is analogous to the self-consistent potential in Hartree theory \cite[Section~1]{lewin2015}, where the state dependence appears in the density. In the present setting, the density is the mean occupation number $\rho_\varphi\coloneq\braket{\varphi,\mcN\varphi}$.
    
    The \textit{Gutzwiller mean-field energy functional} is
    \begin{align}\label{eq:model-functional}
        E_0(\varphi)
            \coloneq \braket{\varphi, h(\varphi) \varphi}
            = \braket{\varphi, V(\mcN) \varphi}-J\abs{\alpha_\varphi}^2
            = J\prth{\rho_\varphi-\abs{\alpha_\varphi}^2}-\mu\rho_\varphi
                +\tfrac12\braket{\varphi,\mcN(\mcN-1)\varphi}.
    \end{align}
    For $\varphi\in\mcD$, the expectation of $h(\varphi)$ is understood as a quadratic form on $\mcD(\mcN)$. The kinetic energy is
    \begin{align*}
        J\prth{\rho_\varphi-\abs{\alpha_\varphi}^2} = J\norm{(a-\alpha_\varphi)\varphi}_{\ell^2}^2 \ge 0.
    \end{align*}
    We call $E_0(\varphi)$ the Gutzwiller functional, referring to Gutzwiller's variational ansatz for interacting electrons \cite{Gutzwiller1963} and its application to lattice bosons by Rokhsar and Kotliar \cite{Rokhsar_Kotliar_1991}. In the homogeneous bosonic ansatz, the trial state is a product of identical one-site states, so the Bose--Hubbard model reduces to the one-site energy \eqref{eq:model-functional}.

	The Gutzwiller functional $E_0(\varphi)$ is invariant under gauge rotations. To see this, note that for $\varphi \in \mcD,\ \theta \in \mbR$ we have
    \begin{align*}
        \braket{e^{i\theta\mcN}\varphi, a e^{i\theta\mcN}\varphi} 
        = \braket{\varphi, e^{-i\theta\mcN} e^{i\theta(\mcN+1)}a \varphi}
        =  e^{i\theta}\braket{\varphi, a \varphi},
    \end{align*}
    and hence
    \begin{align}\label{eq:model-gauge-action}
        \braket{e^{i\theta\mcN}\varphi, a e^{i\theta\mcN}\varphi} = e^{i\theta}\alpha_\varphi,
        \qquad
        E_0(e^{i\theta\mcN}\varphi)=E_0(\varphi),
    \end{align}
    where the invariance of $E_0(\varphi)$ follows since $e^{i\theta\mcN}$ commutes with $V(\mcN)$ and preserves $\abs{\alpha_\varphi}$. This allows restricting the study of $E_0(\varphi)$ to $\alpha_\varphi \ge 0$.

    To analyze the self-consistency of the order parameter, we linearize $h(\varphi)$. For any $\alpha\geq0$, and for $\Phi\coloneq a+a^*$, define the linearized mean-field Hamiltonian
    \begin{align}
        \widetilde{h}(\alpha) \coloneq V(\mcN)-J\alpha\Phi+J\alpha^2,
        \qquad \mcD\prth{\widetilde{h}(\alpha)}\coloneq\mcD(\mcN^2), \label{eq:widetilde-h}
    \end{align}
    with quadratic form domain $\mcD(\mcN)$. Then, for $\varphi \in \mcD$ such that $\alpha_\varphi\geq0$, \eqref{eq:model-functional} becomes
    \begin{align}
        E_0(\varphi) \label{eq:energy-split}
        =\braket{\varphi, \widetilde{h}(\alpha_\varphi)\varphi}.
    \end{align}
    The ground state energy of \eqref{eq:widetilde-h} is
    \begin{align}
        \widetilde{E}_0(\alpha)\coloneq\inf\sigma\big(\widetilde{h}(\alpha)\big). \label{eq:linearized-energy}
    \end{align}
    If $\alpha > 0$ or $\prth{\alpha = 0\text{ and }\mu-J \notin \mbN}$, Proposition~\ref{prop:ground-linear} and Lemma~\ref{lem:ground-zero-response} show that there exists a unique nonnegative normalized ground state of $\widetilde{h}(\alpha)$ denoted $\widetilde{\varphi}_0(\alpha)$. Here, nonnegativity $\widetilde{\varphi}_0(\alpha) \ge 0$ means that its occupation basis coordinates are nonnegative.

    It is useful to view $-J\Phi$ in \eqref{eq:widetilde-h} as a perturbation of the free Hamiltonian $V(\mcN)$. Then $\alpha$ is the perturbation strength, and thus we define the response (induced order parameter) and the susceptibility
    \begin{align}
        &m_0(\alpha) \coloneq \braket{\widetilde{\varphi}_0(\alpha), a\widetilde{\varphi}_0(\alpha)},\qquad \alpha > 0 \text{ or } \prth{\alpha = 0\text{ and }\mu-J \notin \mbN},\notag \\
        &\chi_0(\alpha) \coloneq \frac{m_0(\alpha)}{\alpha},\qquad \alpha > 0. \label{eq:chi0}
    \end{align}
    If $\mu-J \notin \mbN$, then $m_0(0) = 0$, so $\chi_0(0) \coloneq m_0'(0)$ is a continuous extension. If $\mu-J\in \mbN$ we prove in Lemma~\ref{lem:ground-zero-response} that the limits as $\alpha \to 0$ are
    \begin{align}
        m_0(0) \coloneq \frac{\sqrt{\mu-J+1}}{2},\qquad
        \chi_0(0) \coloneq +\infty. \label{eq:chi0-bis}
    \end{align}

\subsection{Results}

    Our main results are the following.
    
    \begin{theorem}[Ground state uniqueness and phase transition]\label{thm:ground-uniqueness}
    Let $E_0$ be the Gutzwiller mean-field energy functional from \eqref{eq:model-functional}, and assume $J>0$ and $\mu\in\mbR$.
        \leavevmode
        \thmit{
        \item\label{item:ground-uniqueness} \textbf{Uniqueness.} $E_0$ has a unique nonnegative minimizer $\varphi_0\in\mcD$ and all of its normalized complex minimizers are
            \begin{align}\label{eq:ground-minimizer-orbit}
                e^{i\gamma}e^{i\theta\mcN}\varphi_0,
                \qquad \gamma,\theta\in\mbR.
            \end{align}
        \item\label{item:ground-self-consistency} \textbf{Self-consistency.} Let $\widetilde{E}_0$ be the ground state energy defined in \eqref{eq:linearized-energy}. Then $\rho\mapsto \widetilde{E}_0(\sqrt{\rho})$ is strictly convex on $[0,\infty)$, and $\alpha_0 \coloneq \braket{\varphi_0, a \varphi_0} \ge 0$ is the unique minimizer of $\widetilde{E}_0$ and satisfies
            \begin{align*}
                E_0(\varphi_0)= \widetilde{E}_0(\alpha_0),\qquad \varphi_0 = \widetilde{\varphi}_0(\alpha_0), \qquad m_0(\alpha_0) = \alpha_0.
            \end{align*}
        \item\label{item:ground-phase-transition} \textbf{Phase transition.} Define the critical hopping $J_c(\mu)$ via
            \begin{align}\label{eq:lobes}
                &\mcL_n(x) \coloneq \frac{x(1-x)}{n+1-x},\qquad x\in\sbra{0, 1},\ n\in\mbN \setminus \sett{0}, \nonumber \\
                &J_c(\mu)\coloneq\mcL_{\ceil{\mu}}(\mu - \floor{\mu}),\qquad \mu > 0.
            \end{align} Then we have the following phases:
            \begin{itemize}
            \item \textbf{Vacuum.} If $\mu \le 0$, then $\varphi_0 = \ket{0}$.
            \item \textbf{Mott insulator.} If $\mu>0$ and $J\leq J_c(\mu)$, then $\mu-J \notin \mbN$ and $\varphi_0 = \ket{n_0},\ \alpha_0=0$.
            \item \textbf{Superfluid.} If $\mu>0$ and $J>J_c(\mu)$, then $\varphi_0>0,\ \alpha_0>0$, and
            \begin{align}\label{eq:occupation-decay}
                \braket{\varphi_0,\mathds{1}_{\mcN\ge n}\varphi_0}
                \leq\frac{\Bigl\lceil 4\mu+2+4J\sqrt{1+4\mu}\Bigr\rceil^{3n}}{n!^3},\qquad n\in\mbN.
            \end{align}
            \end{itemize}
        \item\label{item:ground-iterations} \textbf{Fixed point iterations.} For every $x_0>0$, the successive iterations $x_{n+1}\coloneq m_0(x_n)$, $n\geq0$, converge monotonically to $\alpha_0$.
        \item\label{item:ground-critical-exponent} \textbf{Critical exponent.}
            If $\mu>0,\ \mu\notin\mbN$, then
            \begin{align}\label{eq:ground-critical-equivalence}
                \alpha_0 \asympsim{J\downarrow J_c(\mu)}
                \left(
                    \frac{12(2\ceil{\mu}-\mu)}
                        {(1+\mu-J_c(\mu))
                        \left.\widetilde{E}_0^{(4)}(0)\right|_{J=J_c(\mu)}}
                \right)^{1/2}
                \sqrt{J-J_c(\mu)},\qquad \text{where } \left.\widetilde{E}_0^{(4)}(0)\right|_{J=J_c(\mu)}>0.
            \end{align}
            The critical exponent remains $1/2$ along every $C^1$ path crossing
            the phase boundary at $J>0$ with nonzero normal velocity.
        }
    \end{theorem}
    The proofs are given in Sections~\ref{sec:ground-nonlinear-minimizer} and \ref{ssec:critical-exponent}, see \proofref{proof:ground-main} and \proofref{proof:ground-critical-exponent}. The uniqueness result in part (a) removes the central mathematical obstacle and enables the finer study of phase transitions in parts (b)--(e). Indeed, in this nonlinear mean-field model, one can give a surprisingly complete, rigorous description of the phase transition down to refined features such as the critical exponents, which are ordinarily beyond the scope of rigorous tools. Theorem~\ref{item:ground-critical-exponent} identifies the mean-field transition as second order, since the order parameter $\alpha_0$ is continuous but not differentiable at $J=J_c(\mu)$.

\paragraph{Outline of the proofs.}
    We first establish existence, positivity, and simplicity of the linear ground state for positive sources, then reduce the nonlinear variational problem to the scalar energy $\widetilde{E}_0$. Section~\ref{sec:ground-zero-response} computes the response at zero, including the degenerate case, and gives the cubic expansion when the atomic ground state is simple. 
    
    Section~\ref{sec:ground-correlation} contains the core part of the proof. Proposition~\ref{prop:ground-correlation} uses positivity on a doubled Fock space to prove a strict correlation inequality: The argument is inspired by Miyao's Griffiths correlation inequalities \cite{MiyaoGriffiths}. Lemma~\ref{lem:ground-susceptibility-decay} integrates this inequality and compares the longitudinal and transverse responses to prove $\chi_0'(\alpha)<0$ for $\alpha>0$.
    
    We prove Theorem~\ref{item:ground-uniqueness}--\ref{item:ground-iterations} in Section~\ref{sec:ground-nonlinear-minimizer}. The preceding results verify the hypotheses of the elementary fixed point criterion in Lemma~\ref{lem:positive-fixed-point}, yielding a unique positive fixed point $\alpha_0$ of $m_0$ in the superfluid phase and no positive fixed point otherwise. The Hellmann--Feynman identity then identifies $\alpha_0$ as the unique minimizer of $\widetilde{E}_0$. To prove the occupation bound \eqref{eq:occupation-decay}, we project the ground-state equation onto occupations above a cutoff and iterate the resulting estimate for the tail probability. Section~\ref{ssec:phase-diagram-limits} proves Proposition~\ref{prop:superfluid-ground-limits} about ground state limits from the next Subsection~\ref{ssec:phase-diagram}. In Section~\ref{ssec:critical-exponent}, we use the boundary limit from Proposition~\ref{item:model-boundary-limit} to prove the critical exponent in Theorem~\ref{item:ground-critical-exponent}.

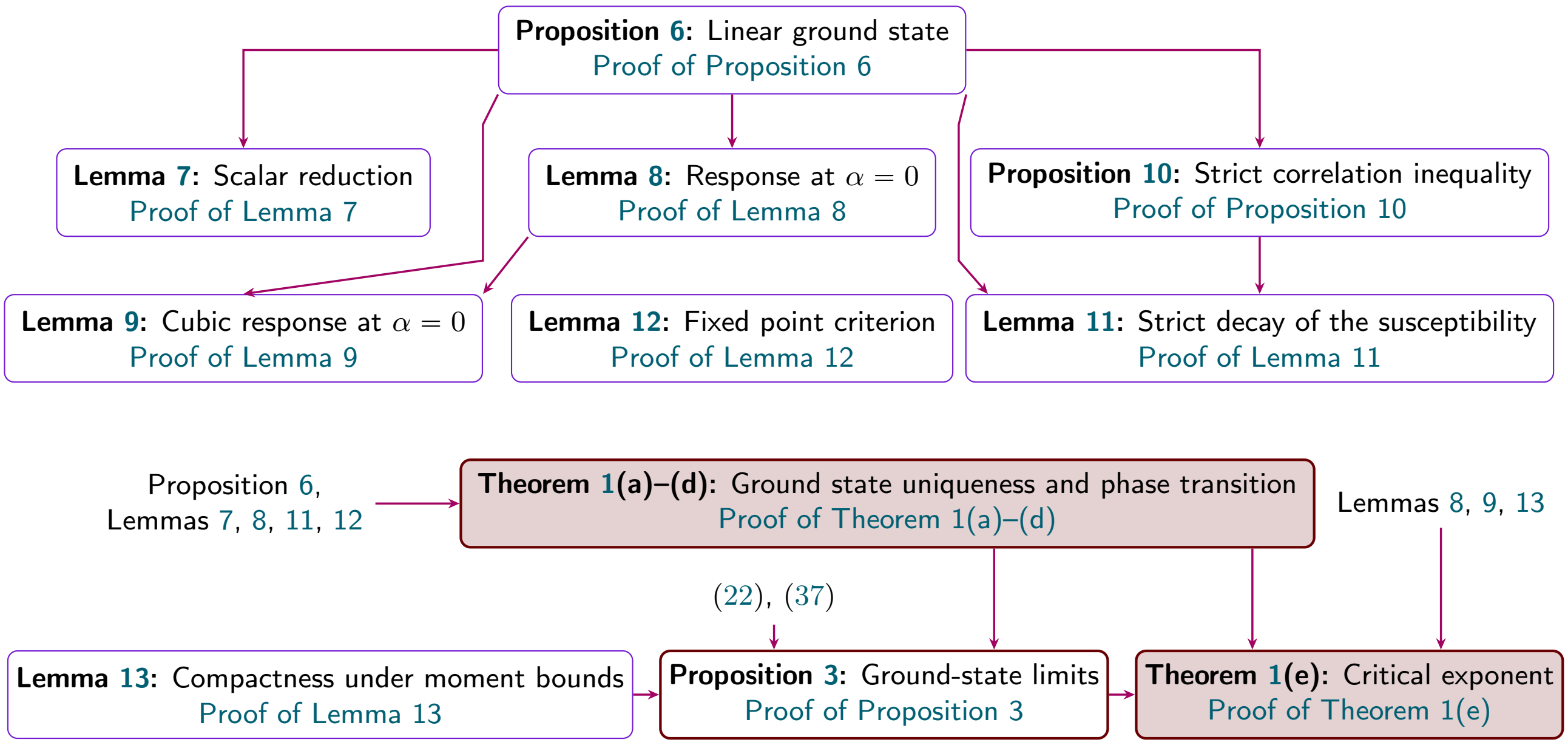
\begin{figure}[H]
        \centering
        \begingroup
        \newcommand{\depNum}[1]{\hyperref[#1]{\ref*{#1}}}
        \newcommand{\depTitle}[2]{\textbf{#1:} #2}
        \newcommand{\depStatement}[3]{%
            \depTitle{#2~\ref{#1}}{\nameref*{#1}}\\
            \proofref{#3}}
        \begin{tikzpicture}[x=1bp,y=-1bp,text=myFont,
            font=\sffamily\fontsize{9}{11}\selectfont,
            box/.style={draw=myPurple,rounded corners=3bp,align=center,
                        minimum height=27bp,inner xsep=5bp,inner ysep=3bp},
            result/.style={box,draw=myRed,line width=.8bp},
            theorem result/.style={result,fill=myRed!18!myPage},
            arrow/.style={draw=myPink,line width=.65bp,-{Stealth[length=3.5bp,width=3bp]}}]

            \node[box] (linear) at (219,0)
                {\depStatement{prop:ground-linear}{Proposition}{proof:ground-linear}};
            \node[box] (reduction) at (68,44)
                {\depStatement{lem:ground-reduction}{Lemma}{proof:ground-reduction}};
            \node[box] (zero) at (219,44)
                {\depStatement{lem:ground-zero-response}{Lemma}{proof:ground-zero-response}};
            \node[box] (correlation) at (382,44)
                {\depStatement{prop:ground-correlation}{Proposition}{proof:ground-correlation}};
            \node[box] (fourth) at (68,89)
                {\depStatement{lem:ground-fourth-order}{Lemma}{proof:ground-fourth-order}};
            \node[box] (fixedpoint) at (219,89)
                {\depStatement{lem:positive-fixed-point}{Lemma}{proof:positive-fixed-point}};
            \node[box] (decay) at (382,89)
                {\depStatement{lem:ground-susceptibility-decay}{Lemma}{proof:ground-susceptibility-decay}};

            \draw[arrow] (linear.west) -| (reduction.north);
            \draw[arrow] (linear.south) -- (zero.north);
            \draw[arrow] (linear.east) -| (correlation.north);
            \draw[arrow] (linear.south west) -- (142,23) -- (142,65) -- (fourth.north);
            \draw[arrow] (linear.south east) -- (289,23) -- (289,65) -- ([xshift=7bp]decay.north west);
            \draw[arrow] (zero.south west) -- (fourth.north east);
            \draw[arrow] (correlation.south) -- (decay.north);

            \node[theorem result] (main) at (267,140)
                {\depTitle{Theorem~\ref{thm:ground-uniqueness}(a)--(d)}{\nameref*{thm:ground-uniqueness}}\\
                \hyperref[proof:ground-main]{Proof of Theorem~\ref*{thm:ground-uniqueness}(a)--(d)}};
            \node[box,anchor=west,inner xsep=2.5bp] (compactness) at (-5,199)
                {\depStatement{lem:compactness}{Lemma}{proof:compactness}};
            \node[result,anchor=west,inner xsep=2.5bp] (limits) at ([xshift=8bp]compactness.east)
                {\depTitle{Proposition~\ref{prop:superfluid-ground-limits}}{\nameref*{prop:superfluid-ground-limits}}\\
                \proofref{proof:superfluid-ground-limits}};
            \node[theorem result,anchor=west,inner xsep=2.5bp] (exponent) at ([xshift=8bp]limits.east)
                {\depTitle{Theorem~\hyperref[item:ground-critical-exponent]{\ref*{thm:ground-uniqueness}}(e)}{Critical exponent}\\
                \hyperref[proof:ground-critical-exponent]{Proof of Theorem~\ref*{thm:ground-uniqueness}(e)}};

            \node[anchor=east,align=center] (main-inputs) at ([xshift=-26bp]main.west)
                {Proposition~\depNum{prop:ground-linear},\\
                Lemmas~\depNum{lem:ground-reduction}, \depNum{lem:ground-zero-response},
                \depNum{lem:ground-susceptibility-decay}, \depNum{lem:positive-fixed-point}};
            \node (limits-inputs) at ([xshift=-34bp,yshift=16bp]limits.north)
                {\eqref{eq:model-coherent-moments}, \eqref{eq:Jc-bound}};
            \node (exponent-inputs) at (438,140)
                {Lemmas~\depNum{lem:ground-zero-response}, \depNum{lem:ground-fourth-order}, \depNum{lem:compactness}};

            \draw[arrow] (main-inputs.east) -- (main.west);
            \draw[arrow] (limits-inputs.south) -- (limits.north -| limits-inputs.south);
            \draw[arrow] ([xshift=34bp]limits.north |- main.south) -- ([xshift=34bp]limits.north);
            \draw[arrow] (compactness.east) -- (limits.west);
            \draw[arrow] ([xshift=-30bp]exponent.north |- main.south) -- ([xshift=-30bp]exponent.north);
            \draw[arrow] (limits.east) -- (exponent.west);
            \draw[arrow] (exponent-inputs.south) -- (exponent.north -| exponent-inputs.south);
        \end{tikzpicture}
        \endgroup
        \caption{Proof dependencies in Sections~\ref{sec:ground-state} and~\ref{sec:ground-phase-properties}.}
        \label{fig:section2-dependencies}
    \end{figure}

    Perturbation theory at $\alpha = 0$ identifies the local stability threshold of the Mott state, but does not determine the global minimizer. The strict decrease of $\chi_0(\alpha)=m_0(\alpha)/\alpha$ implies that there is at most one positive self-consistent solution and, for $\mu-J\notin\mbN$, makes the local condition $m_0'(0)\leq1$ an exact characterization of a zero minimizing order parameter; see Theorem~\ref{item:ground-phase-transition}. For $\mu-J\in\mbN$, the positive-source response has a nonzero limit at zero and the ground state is superfluid for every $J>0$. This gives a rigorous determination of the entire zero-temperature mean-field phase diagram, including its boundary. The proof dependencies are summarized in Figure~\ref{fig:section2-dependencies}.

\subsection{Phase diagram phenomenology}\label{ssec:phase-diagram}

	To complement our main result Theorem~\ref{thm:ground-uniqueness}, let us provide here a more complete discussion of the phase diagram, adding visualizations, a statement of the ground state, its order parameter, its density, and its condensate fraction in various limiting regimes, and stating an open conjecture about the concavity of the response function.

    Let $\varphi_0$ be the normalized nonnegative minimizer of $E_0$ whose uniqueness is proved in Theorem~\ref{thm:ground-uniqueness}. We define the Mott phase by $\alpha_0=0$ and the superfluid phase by $\alpha_0>0$, following the mean-field description in \cite{PhysRevB.40.546,Dynamics_2025,GS_2026}. Let the density be $\rho_0 \coloneq \braket{\varphi_0, \mcN \varphi_0}$. Figure~\ref{fig:mean-field-phase-diagram} shows the phase diagram and the level curves of $\rho_0$. The phase transition and in particular the condensate fraction are better understood by considering a finite lattice $\Lambda$. Then considering only the homogeneous Gutzwiller product state
    \begin{align*}
        \Psi_\Lambda\coloneq\varphi_0^{\otimes|\Lambda|},
    \end{align*}
    reduces the problem to its mean-field description.

    In the Mott regime, the occupation number at every lattice site is fixed to $n_0$, see \eqref{eq:bosons-number}, with no occupation-number fluctuations and the product state is
    \begin{align*}
        \Psi_\Lambda = \ket{n_0}^{\otimes|\Lambda|}.
    \end{align*}
    The mean-field system is an insulator as $n_0$ bosons are localized on every lattice site.

\begin{figure}[H]
        \centering
        \usetikzlibrary{calc}
        \resizebox{10cm}{!}{%
            \begin{tikzpicture}[x=1cm,y=1cm,text=myFont,
                patharrow/.style={-{Stealth[length=3.5mm,width=2.5mm]},line width=1.8pt},
                limit arrow/.style={-{Stealth[length=2mm,width=1.4mm]},line width=1.1pt,
                    every node/.append style={font=\Large}}]
            \def\pathlength{3.9cm}
            \def\limitlength{6.5mm}
            \newcommand{\atomicpath}[3]{
                \coordinate (atomic-end) at (axis cs:0,#1);
                \coordinate (atomic-ray) at (axis cs:.1,{#1+.1*#2});
                \draw[patharrow,myPink] ($(atomic-end)!\pathlength!(atomic-ray)$) -- (atomic-end)
                    node[midway,above,inner sep=.35pt,fill=myPage,font=\small] {\hyperref[item:model-boundary-limit]{(b)}}
                    node[midway,above=7mm,inner sep=0pt] {%
                        \begin{tikzpicture}
                            \draw[limit arrow,myPink] (0,0) node[right] {$\rho_0$}
                                -- ++(180:\limitlength) node[left] {$#3$};
                        \end{tikzpicture}};
            }
            \path[use as bounding box] (0,0) rectangle (24,15);
            \begin{axis}[at={(1.5cm,1.4cm)},anchor=south west,width=21.4cm,height=12.8cm,scale only axis,
             xmin=0,xmax=.5,ymin=-.65,ymax=2.8,
             xlabel={$J$},ylabel={$\mu$},
             xtick={0,.1,.2,.3,.4,.5},ytick={0,1,2},
             axis background/.style={fill=none},axis line style={myFont!65!myPage},tick style={myFont!65!myPage},
             tick label style={font=\large,text=myFont},label style={font=\Large,text=myFont},
             grid=major,grid style={color=myFont!15!myPage},
             clip=true,clip mode=individual,every axis plot/.append style={line width=1pt}]
            \addplot[fill=myFont!10!myPage,draw=none] coordinates {(0,-.65) (.5,-.65) (.5,0) (0,0)} \closedcycle;
            \foreach \n in {1,2,3}{
             \addplot[domain=0:1,samples=201,fill=none,draw=myFont!85!myPage] ({x*(1-x)/(\n+1-x)},{\n-1+x}) \closedcycle;
            }
            \draw[myFont!85!myPage,line width=1.2pt] (axis cs:0,0) -- (axis cs:.5,0);
            \node[font=\Large] at (axis cs:.065,.52) {$\ket1$};
            \node[font=\Large] at (axis cs:.038,1.5) {$\ket2$};
            \node[font=\Large] at (axis cs:.026,2.5) {$\ket3$};
            
            \node[font=\LARGE,anchor=center] at (axis cs:.25,-.325) {Vacuum};
            \atomicpath{0}{1}{\frac12}
            \atomicpath{1}{0}{\frac54}
            \coordinate (vacuum-end) at (axis cs:.20,0);
            \draw[patharrow,myRed] ([yshift=\pathlength]vacuum-end) -- (vacuum-end)
                node[midway,right,font=\small] {\hyperref[item:model-low-density-limit]{(c)}}
                node[midway,left=2mm,inner sep=0pt] {%
                    \begin{tikzpicture}
                        \draw[limit arrow,myRed] (0,0) node[above] {$\dfrac{\alpha_0^2}{\rho_0}$}
                            -- ++(-90:\limitlength) node[below] {$1$};
                    \end{tikzpicture}};
            \draw[patharrow,myGreen] (axis cs:.32,.22) -- ++(0:\pathlength)
                node[midway,above,font=\small] (coherent-item) {\hyperref[item:model-coherent-limit]{(a)}};
            \node[above=1mm,inner sep=0pt,align=center,myGreen,font=\Large] at (coherent-item.north)
                {\begin{tikzpicture}
                     \draw[limit arrow,myGreen] (0,0) node[left] {$\varphi_0$}
                         -- ++(0:\limitlength) node[right] {$\varphi_{\mathrm{coh}}(\sqrt\mu)$};
                 \end{tikzpicture}};
            \draw[patharrow,myYellow] (axis cs:.30,1.55) -- ++(90:\pathlength)
                node[midway,right,font=\small] {\hyperref[item:model-large-density-limit]{(d)}}
                node[midway,left=2mm,inner sep=0pt] {%
                \begin{tikzpicture}
                        \draw[limit arrow,myYellow] (0,0) node[below] {$\rho_0$}
                            -- ++(90:\limitlength) node[above] {$\infty$};
                \end{tikzpicture}};
            \end{axis}
            \end{tikzpicture}
        }
        \caption{Parameter paths of Proposition~\ref{prop:superfluid-ground-limits}. For \ref{item:model-boundary-limit}, $(n,\ s_n)\in\sett{(0,\ 1), (1,\ 0)}$ are shown.}
        \label{fig:ground-state-limits}
    \end{figure}
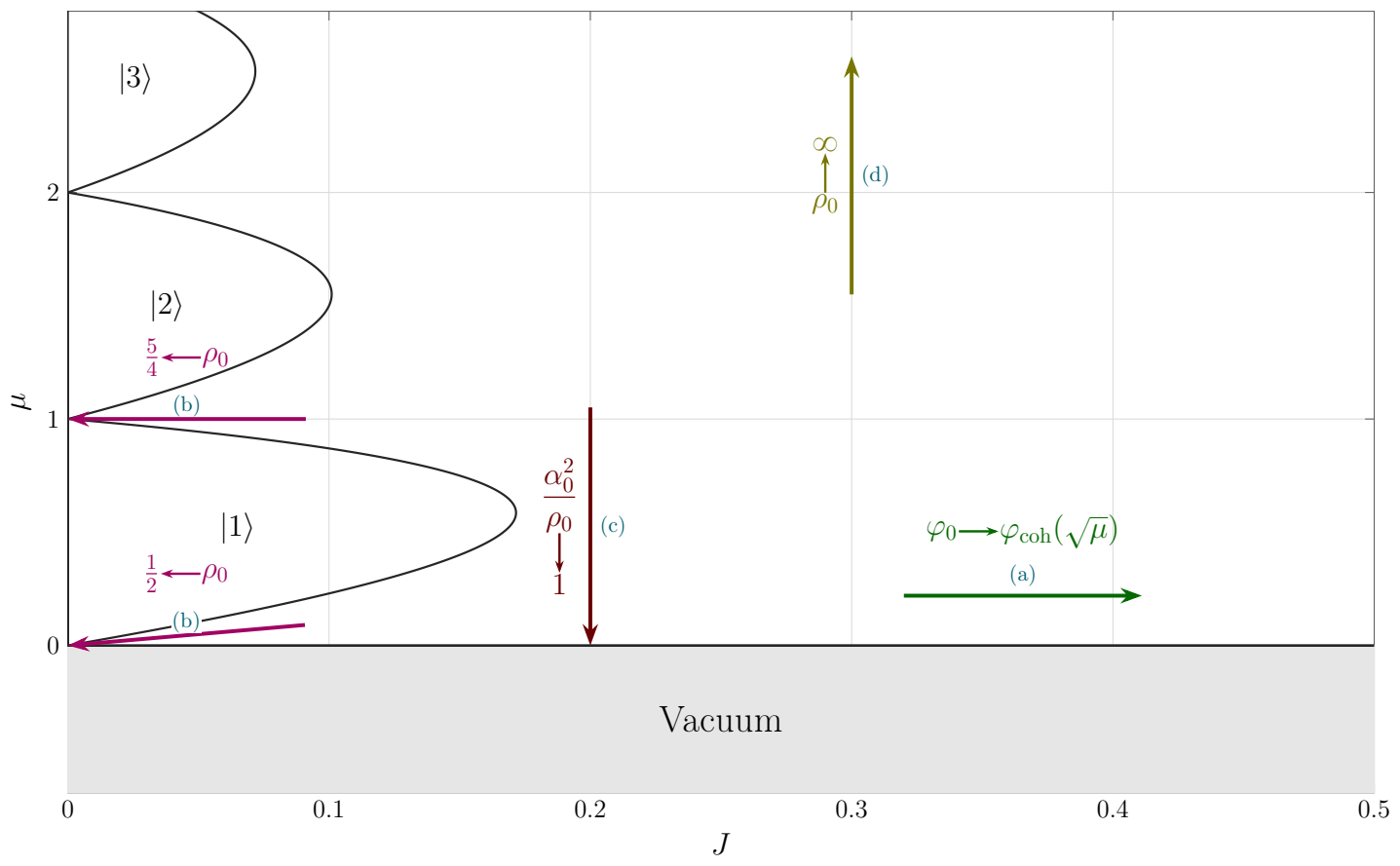

    For $\mu>0$, Theorem~\ref{item:ground-phase-transition} gives $\rho_0>0$. The normalized one-particle density matrix on $L^2(\Lambda)$ has kernel
    \begin{align*}
        \gamma_\Lambda^{(1)}(x,y)\coloneq\frac{\scp{\Psi_\Lambda}{a_y^*a_x\Psi_\Lambda}}{\abs{\Lambda}\rho_0},\qquad x,y \in \Lambda,
    \end{align*}
    with $a_x$ the annihilation operator at site $x$. For the normalized constant mode $c(x)\coloneq\abs{\Lambda}^{-1/2}$, the product structure of $\Psi_\Lambda$ gives
    \begin{align*}
        \scp{\Psi_\Lambda}{a_y^*a_x\Psi_\Lambda}
            =\delta_{x, y}(\rho_0 - \abs{\alpha_0}^2) + \abs{\alpha_0}^2
            = \delta_{x, y}(\rho_0 - \abs{\alpha_0}^2) +\abs{\Lambda}\abs{\alpha_0}^2 \ketbra{c}(x, y),
    \end{align*}
    and so
    \begin{align*}
        \gamma_\Lambda^{(1)}
        =\frac{1}{\abs{\Lambda}}\prth{1-\frac{\abs{\alpha_0}^2}{\rho_0}}
          +\frac{\abs{\alpha_0}^2}{\rho_0}\ketbra{c}.
    \end{align*}
    The mean-field condensate fraction in the thermodynamic limit is
    \begin{align*}
        \braket{c, \gamma_\Lambda^{(1)} c}
            = \frac{1}{\abs{\Lambda}}\prth{1-\frac{\abs{\alpha_0}^2}{\rho_0}} + \frac{\abs{\alpha_0}^2}{\rho_0}
            \cvgto_{\abs{\Lambda}\to\infty}  \frac{\abs{\alpha_0}^2}{\rho_0}.
    \end{align*}
    Thus the constant mode is macroscopically occupied precisely when $\alpha_0>0$. The condensate fraction shown in Figure~\ref{fig:condensate-fraction} converges to $1$ in some limits of Proposition~\ref{prop:superfluid-ground-limits} below.
    \begin{figure}[H]
        \centering
        \begin{minipage}[t]{0.49\linewidth}
            \vspace{0pt}
            \centering
            \includegraphics[width=\linewidth]{Figures/phase_diagram\figurethemesuffix.pdf}
            \captionsetup{justification=raggedright}
            \caption{Mean-field phase diagram: Mott insulator (MI), superfluid (SF). Grey curves show level curves $\rho_0\in \frac{\mbN}{4}$.}
            \label{fig:mean-field-phase-diagram}
        \end{minipage}\hfill
        \begin{minipage}[t]{0.49\linewidth}
            \vspace{0pt}
            \centering
            \includegraphics[width=\linewidth]{Figures/condensate_fraction\figurethemesuffix.pdf}
            \captionsetup{justification=raggedright}
            \caption{Condensate fraction $\alpha_0^2/\rho_0$; grey denotes vacuum, where it is undefined. The lobe boundaries are given by $\mcL_n$ as in \eqref{eq:lobes}.}
            \label{fig:condensate-fraction}
        \end{minipage}
    \end{figure}
    \begin{remark}[Numerical solver]
        We diagonalize $\widetilde{h}(\alpha)-J\alpha^2$ in the occupation basis $(\ket{n})_{n\in\intint{0, 29}}$ and compute $m_0(\alpha)$ from the normalized ground state. Adding $J\alpha^2$ to the lowest eigenvalue gives $\widetilde{E}_0(\alpha)$. In the superfluid phase, $m_0(\alpha)=\alpha$ is solved by bisections of $[0,\sqrt{29}]$. Figures~\ref{fig:mean-field-phase-diagram} and~\ref{fig:condensate-fraction} use a $362\times702$ grid in $(J,\mu)$. The numerical code is available on GitHub~\cite{source-code} and its outputs accessible \href{https://denis-perice.github.io/doc_publications/Gutzwiller_functional_phase_diagram_explorer/phase-diagram.html}{online} \cite{explorer}.
    \end{remark}
    For $\alpha\in\mbC$, define the coherent state
    \begin{align}\label{eq:coh-state}
        &\varphi_{coh}(\alpha)\coloneq e^{-\abs{\alpha}^2/2}
            e^{\alpha a^*}\ket0.
    \end{align}
    By construction,
    \begin{align*}
        a \varphi_{coh}(\alpha) = \alpha \varphi_{coh}(\alpha), \quad \braket{\varphi_{coh}(\alpha), \mcN \varphi_{coh}(\alpha)} = \abs{\alpha}^2.
    \end{align*}
    With $a^*(c)\coloneq\sum\limits_{x\in\Lambda}c(x)a_x^*$, the corresponding macroscopic state is the Bose--Einstein condensate
    \begin{align*}
        \varphi_{coh}(\alpha)^{\otimes|\Lambda|}
            = e^{-|\Lambda|\abs{\alpha}^2/2} e^{\alpha\sqrt{|\Lambda|}\,a^*(c)} \ket{0}^{\otimes\abs{\Lambda}}.
    \end{align*}
    One can now consider various limiting regimes in which the ground state can be explicitly determined, and along with it the order parameter, the density, and the condensate fraction. We have illustrated the limiting regimes of the following Proposition~\ref{prop:superfluid-ground-limits} in Figure~\ref{fig:ground-state-limits}.
    \begin{proposition}[Ground-state limits]\label{prop:superfluid-ground-limits}
        Let $\varphi_0$ be the unique nonnegative minimizer of the Gutzwiller energy functional \eqref{eq:model-functional} given by Theorem~\ref{item:ground-uniqueness}, and assume $J>0$ and $\mu\in\mbR$. Then we have the following limits, where the convergence of $\varphi_0$ holds in the $\ell^2$ norm, except in Item~\ref{item:model-large-density-limit}, where convergence holds weakly.
    \thmit{
    \item\label{item:model-coherent-limit} \textbf{Coherent state limit.} Fix $\mu > 0$. Then
        \begin{align*}
            \prth{\varphi_0,\ \alpha_0,\ \rho_0,\ \frac{\alpha_0^2}{\rho_0}} \cvgto_{J\to\infty} \left(\varphi_{coh}(\sqrt{\mu}),\ \sqrt{\mu},\ \mu,\ 1\right).
        \end{align*}
    \item\label{item:model-boundary-limit} \textbf{Limit at the Mott boundary.}
        Let $\mu\in\mbR_+\setminus\mbN$,
        \begin{align*}
            \prth{\varphi_0,\ \alpha_0,\ \rho_0,\ \frac{\alpha_0^2}{\rho_0}}
            \cvgto_{J\downarrow J_c(\mu)}\big(\ket{\ceil{\mu}},\ 0,\ \ceil{\mu},\ 0\big).
        \end{align*}
        Let $n\in\mbN$, $s_0 \in~]0, 2]$ and $s_n\in\sbra{-n, n+2}$ if $n\ge1$. Set $p\coloneq \frac{n+s_n}{2(n+1)}$. As $J\downarrow0,\ \mu=n+s_nJ$,
        \begin{align*}
            &\varphi_0\to\sqrt{1-p}\ket n+\sqrt p\ket{n+1},\qquad
            \alpha_0\to\sqrt{(n+1)p(1-p)},\\[4mm]
            &\rho_0\to n+p,\qquad
            \frac{\alpha_0^2}{\rho_0}\to\frac{(n+1)p(1-p)}{n+p}.
        \end{align*}
    \item\label{item:model-low-density-limit} \textbf{Low density limit.}
        Let $J>0$,
        \begin{align*}
            \left(\varphi_0,\ \alpha_0,\ \rho_0,\ \frac{\alpha_0^2}{\rho_0}\right)\xrightarrow[\mu\downarrow0]{}\bigl(\lvert0\rangle,\ 0,\ 0,\ 1\bigr).
        \end{align*}
    \item\label{item:model-large-density-limit} \textbf{Large density limit.}
        Let $J>0$,
        \begin{align*}
            \alpha_0\asympsim{\mu\to\infty}\sqrt{\mu},\qquad
            \rho_0\asympsim{\mu\to\infty}\mu,\qquad
            \varphi_0\mathrel{\underset{\mu\to\infty}{\rightharpoonup}}0,\qquad
            \frac{\alpha_0^2}{\rho_0}\cvgto_{\mu\to\infty}1.
        \end{align*}
    }
    \end{proposition}
    The proofs are given in Section~\ref{ssec:phase-diagram-limits}, see \proofref{proof:superfluid-ground-limits}. The quantity $s_n$ in Proposition~\ref{item:model-boundary-limit} is such that the path $\mu=n+s_nJ$ approaches $(0,\ n)$ through the superfluid phase.
    \begin{remark}
        Let $\mu>0$. The occupation number in the coherent state $\varphi_{coh}(\sqrt{\mu})$ of Proposition~\ref{item:model-coherent-limit} has a Poisson distribution of mean $\mu$, with tail
        \begin{align*}
            \braket{\varphi_{coh}(\sqrt{\mu}),\mathds{1}_{\mcN\geq n}\varphi_{coh}(\sqrt{\mu})}
            =e^{-\mu}\sum_{k=n}^{\infty}\frac{\mu^k}{k!}
            \asympsim{n\to\infty}e^{-\mu}\frac{\mu^n}{n!}.
        \end{align*}
        The factor $(n!)^{-3}$ in \eqref{eq:occupation-decay} gives a faster decay for the occupation tail of the superfluid ground state. Thus $\varphi_{coh}(\sqrt{\mu})$ is never the exact ground state at finite $J>J_c(\mu)$, even though Proposition~\ref{item:model-coherent-limit} gives convergence to it in $\ell^2$ as $J\to\infty$, where the bound in \eqref{eq:occupation-decay} is no longer uniform.

        The energy domain $\mcD$ requires only a finite second occupation moment. The factorial tail in \eqref{eq:occupation-decay} gives $\varphi_0\in\mcD(\mcN^k)$ for every $k>0$. Such gains in regularity are common in variational problems. For example, ground states of the Hartree functional belong to the Laplacian domain $H^2$ and can be shown to be smooth, see \cite[Theorem~3 and Proposition~4.1]{MorozVanSchaftingen2013} for the Coulomb case in $\mbR^3$.
    \end{remark}
    \begin{remark}
        At $(J,\ \mu)=(0,\ n)$, $n\in\mbN$, the ground space is spanned by $\ket n$ and $\ket{n+1}$. Up to phase symmetries, every ground state is approached along a superfluid path of Proposition~\ref{item:model-boundary-limit} (except for the vacuum at $(0,\ 0)$). The slope of the path determines the limiting weights of $\ket n$ and $\ket{n+1}$, the occupations of the Mott lobes below and above $\mu=n$, respectively (with the vacuum below $\mu=0$).
    \end{remark}
    Theorem~\ref{item:ground-critical-exponent} gives the critical exponent
    of $\alpha_0$ at strict crossings of the phase boundary,
    including the horizontal slice $\mu=1/2$ shown in
    Figure~\ref{fig:horizontal-observables}.

    \fitplot{
        figure={Figures/horizontal_observables\figurethemesuffix.pdf},
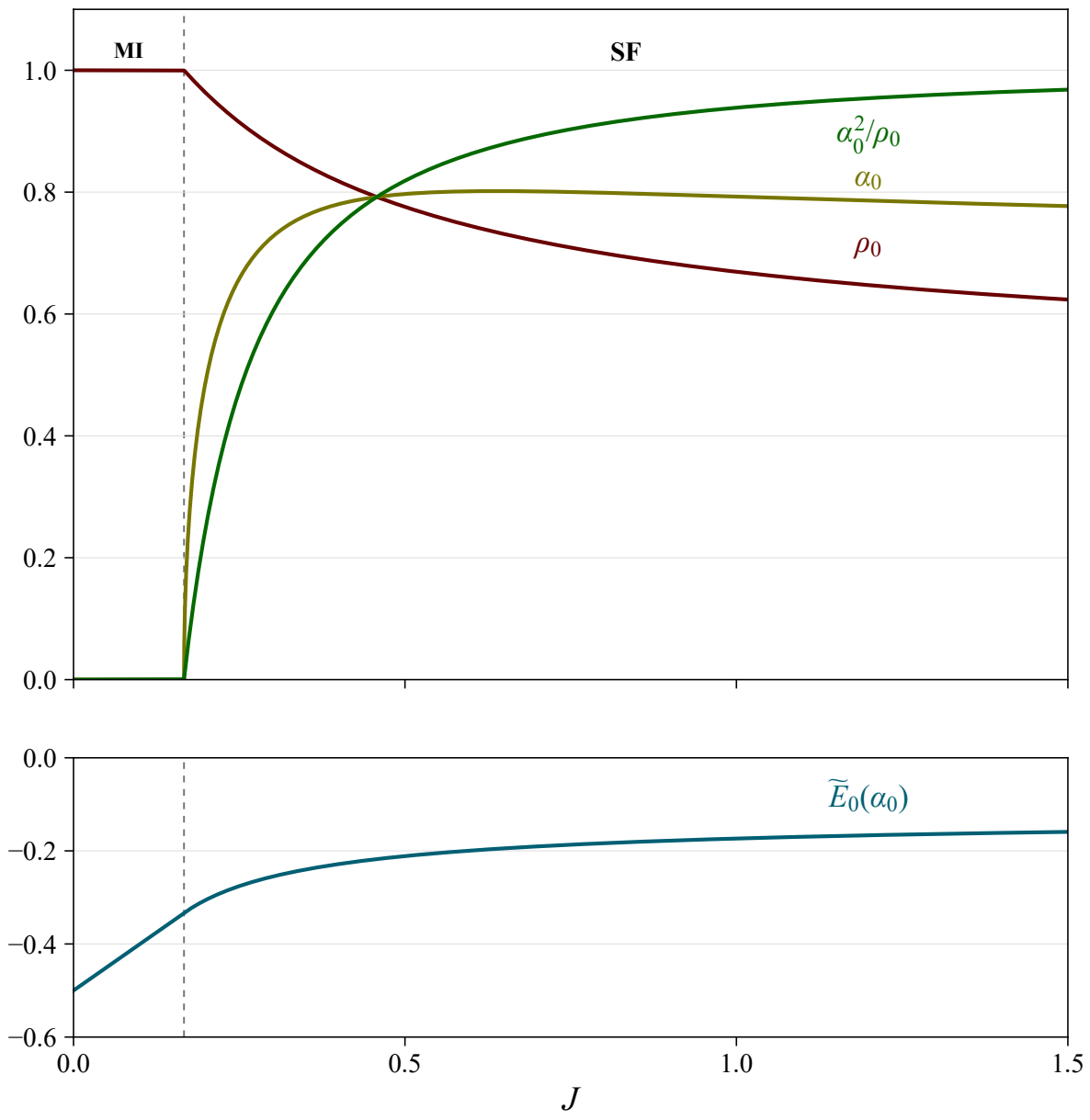
        legend={Observables on the horizontal line $\mu=1/2$. The dashed line marks $J_c(1/2)=1/6$.},
        label={fig:horizontal-observables},
        maxheight=8cm,
        minheight=5cm
    }
	Finally, let us note that the concavity of the response function is an open problem.
	\begin{conjecture*}
        For $J>0$ and $\mu\in\mbR$, we conjecture that the response $m_0(\alpha)$ from \eqref{eq:chi0} is concave, i.e., 
        \begin{align*}
        m_0''(\alpha)\leq0,\qquad \alpha>0.
        \end{align*}
	\end{conjecture*} 
    This is the zero-temperature counterpart of the concavity property considered by Bru and Dorlas \cite[Section~2, p.~180]{BD03} and subsequently by Dorlas, Pastur and Zagrebnov \cite[Remark~2.2]{DorlasPasturZagrebnov2006} in the context of the disordered infinite-range-hopping Bose--Hubbard model. They assume concavity of the finite-temperature source response to infer uniqueness of its positive self-consistent solution. Here, at zero temperature, we establish the weaker property of strict decrease of $m_0(\alpha)/\alpha$ and show that it suffices for uniqueness.

    For $\mu-J\notin\mbN$, the cubic expansion in Lemma~\ref{lem:ground-fourth-order} and analyticity of the response give strict concavity near $\alpha=0$, but for general $\alpha>0$ both the authors and LLMs (as of 14/10/2026) were unsuccessful in solving this question. Lemma~\ref{lem:ground-susceptibility-decay} establishes the strict decrease of $\chi_0(\alpha)=m_0(\alpha)/\alpha$. 

    The conjecture is motivated by the Griffiths--Hurst--Sherman (GHS) inequality \cite[Theorem~1]{GriffithsHurstSherman1970}, which gives concavity of the magnetization in a positive field for classical Ising ferromagnets with pair interactions. Lebowitz gave an alternative proof \cite{LebowitzGHS1974}. For a finite set $\Lambda$, spins $\sigma_x\in\{-1,1\}$, pair couplings $J_{xy}\geq0$, and a uniform external field $H$, let $\braket{\cdot}_{\beta,H}$ denote the Gibbs expectation at inverse temperature $\beta>0$ for the energy
    \begin{align*}
        \mathcal H_H(\sigma)\coloneq
        -\sum_{\{x,y\}\subset\Lambda}J_{xy}\sigma_x\sigma_y
        -H\sum_{x\in\Lambda}\sigma_x.
    \end{align*}
    The magnetization per site satisfies
    \begin{align*}
        M(H)\coloneq\frac1{|\Lambda|}
        \sum_{x\in\Lambda}\braket{\sigma_x}_{\beta,H},
        \qquad M''(H)\leq0,\qquad H>0.
    \end{align*}
    The analogous concavity property for the ground-state response of $\widetilde{h}(\alpha)$ remains open.

    Figures~\ref{fig:phase-samples} and~\ref{fig:response-energy} provide numerical evidence for the conjecture.
    \begin{figure}[H]
        \centering
        \begin{minipage}[t]{0.49\linewidth}
            \vspace{0pt}
            \centering
            \includegraphics[width=\linewidth]{Figures/phase_samples\figurethemesuffix.pdf}
            \captionsetup{justification=raggedright}
            \caption{Crosses $1$--$6$ mark $\mu=1/2$ and $J\in \sett{0.025,0.10,0.16,0.175,0.25,0.325}$.}
            \label{fig:phase-samples}
        \end{minipage}\hfill
        \begin{minipage}[t]{0.49\linewidth}
            \vspace{0pt}
            \centering
            \includegraphics[width=\linewidth,height=0.8\textheight,keepaspectratio]{Figures/response_energy\figurethemesuffix.pdf}
            \captionsetup{justification=raggedright}
            \caption{Response $m_0(\alpha)$ (top) and shifted reduced energy $\widetilde{E}_0(\alpha)-\widetilde{E}_0(0)$ (bottom) for points $1$--$6$ of Figure~\ref{fig:phase-samples}. Fixed points and energy minima are linked by dashed vertical guides.}
            \label{fig:response-energy}
        \end{minipage}
    \end{figure}

    \section{Ground state uniqueness and phase transition}\label{sec:ground-state}

\subsection{Linearization}

    In this section, Proposition~\ref{prop:ground-linear} establishes the spectral properties of $\widetilde{h}(\alpha)$ using Kato's theory~\cite{KatoPerturbation}. Lemma~\ref{lem:ground-reduction} reduces the minimization of $E_0$ to that of $\widetilde{E}_0$ and identifies the corresponding minimizers.

\begin{proposition}[Linear ground state]\label{prop:ground-linear}
    Let $\alpha\geq0$.
\thmit{
    \item\label{item:ground-linear-operator} $\widetilde{h}(\alpha)$ is self-adjoint on $\mcD(\mcN^2)$ and has compact resolvent, with quadratic form domain $\mcD(\mcN)$. In the sense of quadratic forms,
    \begin{align}\label{eq:lower-bound-h}
        \widetilde{h}(\alpha)\geq
        J\alpha^2-\prth{\mu-J+\frac12}_+^2
        -3\prth{\frac{(J\alpha)^4}{4}}^{1/3}.
    \end{align}
    Its ground-state energy satisfies
    \begin{align}\label{eq:upper-bound-e}
        \widetilde{E}_0(\alpha)
        \leq J\alpha^2-\prth{\,
            \frac32(J\alpha)^{4/3}
            + (\mu-J)(J\alpha)^{2/3}}_+.
    \end{align}
    \item\label{item:ground-linear-positivity} If $\alpha>0$, then $\widetilde{E}_0(\alpha)$ is simple and has a unique normalized eigenvector $\widetilde{\varphi}_0(\alpha)>0$.
    \item\label{item:ground-linear-regularity} $\widetilde{E}_0$ is real analytic on $(0,\infty)$, continuous at $\alpha = 0$, and the following map is real analytic
    \begin{align*}
        \begin{array}{rcl}
            (0,\infty)&\to&\prth{\mcD(\mcN^2),\ \norm{(1+\mcN^2)\bullet}_{\ell^2}}\\
            \alpha&\mapsto&\widetilde{\varphi}_0(\alpha)
        \end{array}.
    \end{align*}
    \item\label{item:ground-linear-response} If $\alpha>0$, then
    \begin{align}\label{eq:ground-hellmann-feynman}
        \widetilde{E}_0^{\,\prime}(\alpha)=2J\bigl(\alpha-m_0(\alpha)\bigr), \qquad m_0(\alpha) > 0.
    \end{align}
    }
\end{proposition}

\begin{proof}\prooflabel{proof:ground-linear}{Proposition~\ref*{prop:ground-linear}}
\subproof{proof of Proposition~\ref{item:ground-linear-operator}.}

    Let $\varepsilon>0$ and $u\in\mcD(\mcN^2)$. The Cauchy--Schwarz and Young inequalities give
    \begin{align}
        &\norm{\mcN u}_{\ell^2}
        \leq\varepsilon\norm{\mcN^2u}_{\ell^2}
             +\frac1{4\varepsilon}\norm{u}_{\ell^2},\label{eq:ground-relative-number}\\
        &\norm{\Phi u}_{\ell^2}
        \leq2\norm{(\mcN+1)^{1/2}u}_{\ell^2}
        \leq2\norm{\mcN u}_{\ell^2}+2\norm{u}_{\ell^2}.\label{eq:ground-relative-field}
    \end{align}
    Thus both $\mcN$ and $\Phi$ have relative bound zero with respect to $\mcN^2$. Self-adjointness on $\mcD(\mcN^2)$ follows from the self-adjointness of $\mcN^2$ and the Kato--Rellich theorem \cite[Chapter~V, Theorem~4.3]{KatoPerturbation}. Similarly, the form domain is the one of $\mcN^2$, i.e. $\mcD(\mcN)$.

    For $\varphi\in\mcD$, the inequalities $\norm{\mcN\varphi}_{\ell^2}^2\geq\rho_\varphi^2$ and $\abs{\alpha_\varphi}\leq\sqrt{\rho_\varphi}$ give
    \begin{align}\label{eq:lower-bound-start}
        \scp{\varphi}{\widetilde{h}(\alpha)\varphi}
        \geq J\alpha^2+\frac12\rho_\varphi^2
            -\prth{\mu-J+\frac12}\rho_\varphi
            -2J\alpha\sqrt{\rho_\varphi}.
    \end{align}
    Young's inequality yields
    \begin{align*}
        &\prth{\mu-J+\frac12}\rho_\varphi
        \leq\frac14\rho_\varphi^2
            +\prth{\mu-J+\frac12}_+^2,\\
        &2J\alpha\sqrt{\rho_\varphi}
            \leq \frac{(\sqrt{\rho_\varphi})^4}{4}+\frac34(2J\alpha)^{4/3}
            = \frac14\rho_\varphi^2 +3\prth{\frac{(J\alpha)^4}{4}}^{1/3}.
    \end{align*}
    Inserting these estimates in \eqref{eq:lower-bound-start} proves \eqref{eq:lower-bound-h}.

    After adding a sufficiently large multiple of $\norm{u}_{\ell^2}^2$, the form norm is equivalent to $\norm{(1+\mcN)\bullet}_{\ell^2}$ on $\mcD(\mcN)$. The compact embedding $\mcD(\mcN)\hookrightarrow\ell^2$ gives compact resolvent and hence a ground eigenvector.

    For the upper bound, we use the coherent trial state \eqref{eq:coh-state}. Using $\mcN(\mcN - 1)=(a^*)^2a^2$ gives
    \begin{align}\label{eq:model-coherent-moments}
        \braket{\varphi_{coh}(\alpha), \mcN(\mcN-1)\varphi_{coh}(\alpha)}
            = \braket{a^2\varphi_{coh}(\alpha), a^2\varphi_{coh}(\alpha)} 
            = \alpha^4.
    \end{align}
    Taking $\beta\coloneq(J\alpha)^{1/3}$,
    \begin{align*}
        \widetilde{E}_0(\alpha)
        &\leq \braket{\varphi_{coh}(\beta), \widetilde{h}(\alpha) \varphi_{coh}(\beta)}\\
        &=J\alpha^2+\frac12\beta^4-(\mu-J)\beta^2-2J\alpha\beta
        =J\alpha^2-\frac32(J\alpha)^{4/3}
            -(\mu-J)(J\alpha)^{2/3}.
    \end{align*}
    The vacuum trial state gives the upper bound $J\alpha^2$, yielding \eqref{eq:upper-bound-e}.
 
\subproof{proof of Proposition~\ref{item:ground-linear-positivity}.}

    For $\alpha>0$, let $\widetilde{\varphi}$ be a normalized ground eigenvector of $\widetilde{h}(\alpha)$ and write
    \begin{align*}
        \widetilde{\varphi}=\sum_{n\geq0}\widetilde{\varphi}_n\ket{n},
        \qquad \widetilde{\varphi}_n\coloneq\braket{n\mid\widetilde{\varphi}}.
    \end{align*}
    Consider $\abs{\widetilde{\varphi}}\coloneq\sum\limits_{n\geq0}\abs{\widetilde{\varphi}_n}\ket{n} \in \mcD(\mcN^2)$, also normalized. We obtain
    \begin{align}
        \scp{\widetilde{\varphi}}{\widetilde{h}(\alpha)\widetilde{\varphi}}
        &=J\alpha^2+\sum_{n\geq0}V(n)\abs{\widetilde{\varphi}_n}^2
          -2J\alpha\sum_{n\geq0}\sqrt{n+1}\,\Re\bigl(\overline{\widetilde{\varphi}_n}\,\widetilde{\varphi}_{n+1}\bigr)\notag\\
        &\geq J\alpha^2+\sum_{n\geq0}V(n)\abs{\widetilde{\varphi}_n}^2
          -2J\alpha\sum_{n\geq0}\sqrt{n+1}\,\abs{\widetilde{\varphi}_n}\abs{\widetilde{\varphi}_{n+1}}
        =\scp{\abs{\widetilde{\varphi}}}{\widetilde{h}(\alpha)\abs{\widetilde{\varphi}}}. \label{eq:abs-varphi}
    \end{align}
    So $\abs{\widetilde{\varphi}}$ is a ground eigenvector. Its eigenvalue equation reads
    \begin{align} \label{eq:EL-ground-state}
        \bigl(V(n)+J\alpha^2-\widetilde{E}_0(\alpha)\bigr)\abs{\widetilde{\varphi}_n}
        =J\alpha\bigl(\sqrt{n}\,\abs{\widetilde{\varphi}_{n-1}}+\sqrt{n+1}\,\abs{\widetilde{\varphi}_{n+1}}\bigr),
        \qquad n\geq0,
    \end{align}
    with $\widetilde{\varphi}_{-1}\coloneq0$. If a coefficient vanishes, the nonnegative terms on the right force each neighboring coefficient to vanish and induction contradicts normalization. Thus $\abs{\widetilde{\varphi}} > 0$.

    \eqref{eq:EL-ground-state} also proves that every ground state occupation coefficient is determined from the vacuum ($n=0$) coefficient. The ground eigenspace is therefore one-dimensional, and $\abs{\widetilde{\varphi}}$ is its unique normalized strictly positive eigenvector.

\subproof{proof of Proposition~\ref{item:ground-linear-regularity}.}

    By \eqref{eq:ground-relative-number} and \eqref{eq:ground-relative-field}, the polynomial family
    \begin{align*}
        \widetilde{h}(z)\coloneq V(\mcN)-Jz\Phi+Jz^2,\quad z\in\mbC,
    \end{align*}
    is closed on $\mcD(\mcN^2)$, hence analytic of type (A) \cite[Chapter~IV, Theorem~1.1, and Chapter~VII, \S2.1]{KatoPerturbation}. Norm-resolvent continuity and the locally uniform bound \eqref{eq:lower-bound-h} give continuity of $\widetilde E_0$ at $\alpha=0$. For $\alpha>0$, simplicity gives an analytic ground eigenvalue. $\widetilde{\varphi}_0(\alpha)$ is real analytic in the graph norm by \cite[Chapter~VII, Theorem~3.9 and \S2.4, Eq.~(2.17)]{KatoPerturbation}.

\subproof{proof of Proposition~\ref{item:ground-linear-response}.}

    For $\alpha>0$, differentiating its eigenvalue equation and using normalization gives the Hellmann--Feynman identity
    \begin{align*}
        \widetilde{E}_0^{\,\prime}(\alpha)
        =J\scp{\widetilde{\varphi}_0(\alpha)}{(2\alpha-\Phi)\widetilde{\varphi}_0(\alpha)}
        =2J\bigl(\alpha-m_0(\alpha)\bigr).
    \end{align*}
    The last equality uses that $\widetilde{\varphi}_0(\alpha)$ has real coefficients; their strict positivity also gives $m_0(\alpha)>0$.
\end{proof}

    \begin{lem}[Scalar reduction]\label{lem:ground-reduction}
        With the notation from Section~\ref{ssec:model},
        \begin{align}\label{eq:scalar-reduction}
            \inf_{\varphi\in\mcD}E_0(\varphi)
            =\inf_{\alpha\geq0}\widetilde{E}_0(\alpha)>-\infty.
        \end{align}
        If $\alpha_0$ minimizes $\widetilde{E}_0$, every normalized ground state $\widetilde{\varphi}$ of $\widetilde{h}(\alpha_0)$ minimizes $E_0$ and satisfies $\alpha_{\widetilde{\varphi}}=\alpha_0$. Conversely, if $\varphi$ minimizes $E_0$ and $\alpha_\varphi\geq0$, then $\alpha_\varphi$ minimizes $\widetilde{E}_0$ and $\varphi$ is a ground state of $\widetilde{h}(\alpha_\varphi)$.
    \end{lem}

    \begin{proof}\prooflabel{proof:ground-reduction}{Lemma~\ref*{lem:ground-reduction}}
        Let $\varphi\in\mcD$ and $\alpha\geq0$. By \eqref{eq:model-functional},
        \begin{align}
            \scp{\varphi}{\widetilde{h}(\alpha)\varphi}
                &=J\alpha^2+\scp{\varphi}{V(\mcN)\varphi}
                    -J\alpha\bigl(\alpha_\varphi+\overline{\alpha_\varphi}\bigr)
                =J\alpha^2+E_0(\varphi)+J\abs{\alpha_\varphi}^2
                    -J\alpha\bigl(\alpha_\varphi+\overline{\alpha_\varphi}\bigr)\notag\\
                &=E_0(\varphi)+J\abs{\alpha-\alpha_\varphi}^2
                \ge E_0(\varphi).\label{eq:ground-square}
        \end{align}
        If $\alpha=\alpha_\varphi$, this recovers \eqref{eq:energy-split}. Minimizing over $\mcD$,
        \begin{align*}
            \widetilde{E}_0(\alpha) = \inf_{\varphi\in\mcD} \scp{\varphi}{\widetilde{h}(\alpha)\varphi} \ge \inf_{\varphi\in\mcD}E_0(\varphi).
        \end{align*}
        Minimizing over $\alpha \ge 0$ yields the upper bound in \eqref{eq:scalar-reduction}. Let $\varphi \in \mcD$. Similarly to \eqref{eq:abs-varphi}, $E_0(\varphi) \ge E_0(\abs{\varphi})$ since $\abs{\alpha_\varphi} \le \alpha_{\abs{\varphi}}$. Using the variational inequality for $\widetilde{h}(\alpha)$,
        \begin{align*}
            \widetilde{E}_0(\alpha) 
                \le \scp{\abs{\varphi}}{\widetilde{h}(\alpha)\abs{\varphi}} 
                = E_0(\abs{\varphi})+J\abs{\alpha-\alpha_{\abs{\varphi}}}^2
                \le E_0(\varphi)+J\abs{\alpha-\alpha_{\abs{\varphi}}}^2.
        \end{align*}
        Minimizing over $\alpha \ge 0$, we obtain
        \begin{align*}
            \inf_{\alpha\geq0}\widetilde{E}_0(\alpha) \le E_0(\varphi).
        \end{align*}
        Then minimizing over $\varphi$ yields the lower bound in \eqref{eq:scalar-reduction}. By \eqref{eq:lower-bound-h}, the common infimum is finite:
        \begin{align}\label{eq:ground-coercivity}
            \widetilde{E}_0(\alpha)
            \geq J\alpha^2-\prth{\mu-J+\frac12}_+^2
                -3\prth{\frac{(J\alpha)^4}{4}}^{1/3}
            \cvgto_{\alpha\to\infty}\infty.
        \end{align}
        If $\alpha_0$ minimizes $\widetilde{E}_0$ and $\widetilde{\varphi}$ is a normalized ground state of $\widetilde{h}(\alpha_0)$, then \eqref{eq:ground-square} and \eqref{eq:scalar-reduction} give
        \begin{align*}
            \widetilde{E}_0(\alpha_0)
                = \braket{\widetilde{\varphi}, \widetilde{h}(\alpha_0)\widetilde{\varphi}}
                = E_0(\widetilde{\varphi})+J\abs{\alpha_0-\alpha_{\widetilde{\varphi}}}^2 
                \geq \inf_{\varphi\in\mathcal D}E_0(\varphi)+J\abs{\alpha_0-\alpha_{\widetilde{\varphi}}}^2
                = \widetilde{E}_0(\alpha_0)+J\abs{\alpha_0-\alpha_{\widetilde{\varphi}}}^2.
        \end{align*}
        Thus $\alpha_{\widetilde{\varphi}}=\alpha_0$ and $E_0(\widetilde{\varphi})=\widetilde{E}_0(\alpha_0)$.
        
        Conversely, let $\varphi \in \mcD$ minimize $E_0$ with $\alpha_\varphi\geq0$. With \eqref{eq:energy-split} and \eqref{eq:scalar-reduction},
        \begin{align*}
            \inf_{\alpha\geq0}\widetilde{E}_0(\alpha)
            \leq \widetilde{E}_0(\alpha_\varphi)
            \leq \braket{\varphi, \widetilde{h}(\alpha_\varphi) \varphi}
            = E_0(\varphi)
            =\inf_{\alpha\geq0}\widetilde{E}_0(\alpha).
        \end{align*}
        Equality proves that $\alpha_\varphi$ minimizes $\widetilde{E}_0$ and that $\widetilde{E}_0(\alpha_\varphi) = \braket{\varphi, \widetilde{h}(\alpha_\varphi) \varphi}$.
    \end{proof}

\subsection{Perturbation theory at \texorpdfstring{$\alpha = 0$}{alpha = 0}}\label{sec:ground-zero-response}

    The following lemma derives the superfluidity criterion $\chi_0(0)>1$ by perturbation theory at $\alpha=0$ \cite{KatoPerturbation}. Following the standard mean-field calculation in the physics literature \cite[Section~III, Eqs.~(26)--(29), (32), and (33)]{vanOosten2001}, \cite[Eqs.~(98)--(100)]{BradlynDosSantosPelster2009}, \cite[Section~II]{KublerEtAl2019}, we expand $\widetilde{E}_0(\alpha)$ to fourth order to prove the critical exponent $1/2$ in Theorem~\ref{item:ground-critical-exponent}.
    \begin{lem}[Response at $\alpha = 0$]\label{lem:ground-zero-response}
        If $\mu-J \notin \mbN$, then
        \begin{align}
            &m_0(\alpha) \asympeq{\alpha\to0}
                \syst{&\dfrac{J\alpha}{J-\mu}+ \mathcal O(\alpha^2), \qquad \text{if } \mu<J, \\[4mm]
                &\dfrac{J\alpha}{\mcL_{n_0}\big(n_0-(\mu-J)\big)} + \mathcal O(\alpha^2),\qquad \text{if } \mu>J,} \label{eq:ground-zero-response}\\[4mm]
            &\widetilde{E}_0(\alpha) \asympeq{\alpha\to0} V(n_0)+J(1-m_0'(0))\alpha^2+\mathcal O(\alpha^4). \label{eq:ground-zero-expansion}
        \end{align}
        If instead $\mu-J\in\mbN$, then
        \begin{align}
            &m_0(\alpha) \asympeq{\alpha\to0}\frac{\sqrt{n_0+1}}2+\mathcal O(\alpha),\label{eq:ground-degenerate-response}\\
            &\widetilde{E}_0(\alpha) \asympeq{\alpha\to0} V(n_0)-J\sqrt{n_0+1}\,\alpha+\mathcal O(\alpha^2). \label{eq:ground-degenerate-expansion}
        \end{align}
        In both cases, if $\mu>0$, then
        \begin{align*}
            \chi_0(0) > 1 \iff J > J_c(\mu),\qquad
            \chi_0(0) = 1 \iff J = J_c(\mu).
        \end{align*}
    \end{lem}

\begin{proof}\prooflabel{proof:ground-zero-response}{Lemma~\ref*{lem:ground-zero-response}}
    From \eqref{eq:convention}, $V$ has a positive gap, a degenerate ground state if and only if $\mu-J \in \mbN$, and
    \begin{align}\label{eq:ground-atomic-gaps}
        V(n+1)-V(n)=n+J-\mu,\qquad n\in\mbN.
    \end{align}

\subproof{$\mu-J\notin\mbN$.}
    Noticing that $\widetilde{E}_0(\alpha)$ is even because
    \begin{align*}
        \widetilde{h}(-\alpha)=e^{i\pi\mcN}\widetilde{h}(\alpha)e^{-i\pi\mcN},
    \end{align*}
    second order perturbation theory \cite[Chapter~VII, \S1.5, and Chapter~II, \S2.2, Eq.~(2.33)]{KatoPerturbation} gives
    \begin{align*}
        \widetilde{E}_0(\alpha) \asympeq{\alpha\to0} V(n_0) +J\alpha^2 -J^2\alpha^2\sum_{n\in\mbN \setminus\sett{n_0}}\frac{\abs{\braket{n|\Phi|n_0}}^2}{V(n)-V(n_0)} +\mathcal O(\alpha^4).
    \end{align*}
    Differentiating \eqref{eq:ground-hellmann-feynman},
    \begin{align}\label{eq:ground-susceptibility-sum}
        m_0'(0)
        &=1-\frac{\widetilde{E}_0^{\,\prime\prime}(0)}{2J}
        =J\sum_{n\in\mbN \setminus\sett{n_0}}
        \frac{|\braket{n|\Phi|n_0}|^2}{V(n)-V(n_0)}.
    \end{align}
    For $\mu<J$, $n_0 = 0$ and only $n=1$ contributes. With \eqref{eq:ground-atomic-gaps},
    \begin{align*}
        m_0'(0) = \frac{J}{V(1)-V(0)} = \frac{J}{J-\mu}.
    \end{align*}
    For $\mu>J$, the occupations $n=n_0\pm1$ contribute. Recalling \eqref{eq:bosons-number}, $n_0 = \ceil{\mu-J}$, so by \eqref{eq:ground-atomic-gaps} and \eqref{eq:lobes},
    \begin{align}
        m_0'(0)
        &=\frac{J(n_0+1)}{V(n_0+1)-V(n_0)}
          +\frac{Jn_0}{V(n_0-1)-V(n_0)}
        =\frac{J(n_0+1)}{n_0+J-\mu}
          +\frac{Jn_0}{\mu-J-n_0+1} \label{eq:particle-hole} \\
        &=\frac{J(\mu-J+1)}{(n_0+J-\mu)(\mu-J-n_0+1)}
        = J\frac{n_0+1-\big(n_0 - (\mu - J)\big)}{\big(n_0-(\mu-J)\big)\Big(1-\big(n_0-(\mu-J)\big)\Big)} \notag\\
        &= \frac{J}{\mcL_{n_0}\big(n_0-(\mu-J)\big)}. \notag
    \end{align}
    Analyticity of $m_0$ and $m_0(0)=0$ now give \eqref{eq:ground-zero-response}. Taylor expansion, with the second derivative given by \eqref{eq:ground-susceptibility-sum}, yields \eqref{eq:ground-zero-expansion}.

\subproof{$\mu-J\in\mbN$.}

    In the ground-state basis $(\ket{n_0},\ \ket{n_0+1})$ of $V(\mcN)$,
    \begin{align}\label{eq:ground-matrix}
        (\braket{k|-J\Phi|\ell})_{k,\ell\in\{n_0,n_0+1\}} = -J\sqrt{n_0+1}
        \begin{pmatrix}0&1\\1&0\end{pmatrix}.
    \end{align}
    The eigenvalues are $\pm J\sqrt{n_0+1}$, with eigenvectors $(\ket{n_0}\mp\ket{n_0+1})/\sqrt2$. Analytic perturbation theory selects the ground-state of \eqref{eq:ground-matrix} as $\alpha \to 0$ \cite[Chapter~II, \S2.3, Eq.~(2.38), and Chapter~VII, \S3.1]{KatoPerturbation}, so
    \begin{align*}
        \widetilde{\varphi}_0(\alpha)\cvgto_{\alpha\to0}
        \frac{\ket{n_0}+\ket{n_0+1}}{\sqrt2}
        \quad\text{in }\prth{\mcD(\mcN^2),\ \norm{(1+\mcN^2)\bullet}_{\ell^2}}.
    \end{align*}
    \eqref{eq:ground-degenerate-response} follows by analyticity:
    \begin{align*}
        m_0(\alpha)
        \asympeq{\alpha\to0}
        \tfrac12\braket{n_0\mid a\mid n_0+1}+\mathcal O(\alpha)
        \asympeq{\alpha\to0}\frac{\sqrt{n_0+1}}2+\mathcal O(\alpha).
    \end{align*}
    \eqref{eq:ground-degenerate-expansion} is proved by integrating \eqref{eq:ground-hellmann-feynman} and using \eqref{eq:ground-degenerate-response}
    \begin{align*}
        \widetilde{E}_0(\alpha)
        =V(n_0) + 2J\int_0^\alpha (s-m_0(s))\,\mathrm{d}s
        \asympeq{\alpha\to0}V(n_0) -J\sqrt{n_0+1}\,\alpha+\mathcal O(\alpha^2).
    \end{align*}

\subproof{phase criterion.}

    \ssubproof{$0<\mu\leq n_0$.} Here \eqref{eq:bosons-number} gives $0\le n_0-1<\mu-J<\mu\leq n_0$. In particular, $\mu>J$, $\mu-J\notin\mbN$ and $\ceil{\mu}=n_0$. By \eqref{eq:lobes},
    \begin{align*}
        J_c(\mu)=\mcL_{n_0}(\mu-n_0+1)
        =\frac{(n_0-\mu)(\mu-n_0+1)}{2n_0-\mu},
    \end{align*}
    also at $\mu=n_0$, since $\mcL_{n_0}(1)=\mcL_{n_0}(0)=0$. $m_0'(0) = \chi_0(0)$ and \eqref{eq:ground-zero-response} yields
    \begin{align}\label{eq:ground-critical-difference}
        \chi_0(0)-1
        &=\frac{J(\mu-J+1)-(n_0+J-\mu)(\mu-J-n_0+1)}
                {(n_0+J-\mu)(\mu-J-n_0+1)}\notag
        =\frac{J(2n_0-\mu)-(n_0-\mu)(\mu-n_0+1)}
                {(n_0+J-\mu)(\mu-J-n_0+1)}\notag\\
        &=\frac{(2n_0-\mu)(J-J_c(\mu))}
                {(n_0+J-\mu)(\mu-J-n_0+1)}.
    \end{align}
    The two gaps in the denominator and $2n_0-\mu$ are positive, so $\chi_0(0)-1$ has the sign of $J-J_c(\mu)$, including equality.

    \ssubproof{case $\mu>n_0$.} By \eqref{eq:bosons-number}, $\mu-J\leq n_0\leq\floor{\mu}$. From \eqref{eq:lobes},
    \begin{align}
        \mcL_n(x)<x,\qquad 0<x\leq1,\ n\in\mbN\setminus\sett{0}. \label{eq:Jc-bound}
    \end{align}
    If $\mu\notin\mbN$, then $J_c(\mu)<\mu-\floor{\mu}\leq J$. If $\mu\in\mbN\setminus\sett{0}$, then $J_c(\mu)=0<J$. In either case, $\chi_0(0)>1$:
    \begin{itemize}
        \item if $\mu<J$, then $\mu-J\notin\mbN$ and \eqref{eq:ground-zero-response} gives
        \begin{align*}
            \chi_0(0)=\frac{J}{J-\mu} >1,
        \end{align*}
        \item if $\mu-J\in\mbN$, then \eqref{eq:ground-degenerate-response} implies that $\chi_0(0)=+\infty$,
        \item if $\mu>J$ and $\mu-J\notin\mbN$, then $\mu-J<n_0<\mu$ by \eqref{eq:bosons-number} so $0< n_0 + J - \mu < J$. With \eqref{eq:particle-hole},
        \begin{align*}
            \chi_0(0)= \frac{J(n_0+1)}{n_0+J-\mu}+\frac{Jn_0}{\mu-J-n_0+1}
            \geq\frac{J(n_0+1)}{n_0+J-\mu}>n_0+1\geq1.
        \end{align*}
    \end{itemize}
\end{proof}

For $\alpha > 0$ or $\prth{\alpha = 0\text{ and }\mu-J \notin \mbN}$ set the orthogonal projection and the resolvent
\begin{align}\label{eq:resolvent}
    Q(\alpha)\coloneq1-\ketbra{\widetilde{\varphi}_0(\alpha)},\qquad
    R(\alpha)\coloneq Q(\alpha)
    \left.\prth{\widetilde{h}(\alpha)-\widetilde{E}_0(\alpha)}\right|_{Q(\alpha)\ell^2}^{-1}
    Q(\alpha).
\end{align}

\begin{lem}[Cubic response at $\alpha=0$]\label{lem:ground-fourth-order}
    If $\mu - J \notin\mbN$, then
    \begin{align}\label{eq:ground-fourth-expansion}
        \frac{m_0'(0)\alpha-m_0(\alpha)}{\alpha^3}
        \cvgto_{\alpha\downarrow0}
        \frac{\widetilde E_0^{(4)}(0)}{12J}>0.
    \end{align}
    The convergence is locally uniform in \((J,\mu)\).
\end{lem}

\begin{proof}\prooflabel{proof:ground-fourth-order}{Lemma~\ref*{lem:ground-fourth-order}}
\subproof{fourth-order perturbation theory.}

    Recalling \eqref{eq:bosons-number}, since $\braket{n_0|\Phi|n_0}=0$, with the reduced resolvent from \eqref{eq:resolvent}, fourth-order perturbation theory \cite[Chapter~II, \S2.2, Eq.~(2.33), pp.~79--80, and Chapter~VII, \S2.3, Remark~2.10]{KatoPerturbation} gives
    \begin{align}\label{eq:ground-quartic-resolvent}
        \frac{\widetilde{E}_0^{(4)}(0)}{24J^4}
        =\braket{n_0|\Phi R(0)\Phi|n_0}\braket{n_0|\Phi R(0)^2\Phi|n_0}
        -\braket{n_0|\Phi R(0)\Phi R(0)\Phi R(0)\Phi|n_0}.
    \end{align}
    Let $k \in\mbZ\setminus\sett{0}$ such that $n_0+k \ge 0$. Define the gap
    \begin{align*}
        \Delta_k\coloneq V(n_0+k)-V(n_0).
    \end{align*}
    Because $n_0$ is the unique minimizer of $V,\ \Delta_k > 0$. Using
    \begin{align*}
        R(0)\ket{n_0}=0,\qquad R(0)\ket{n_0+k}=\Delta_k^{-1}\ket{n_0+k},
    \end{align*}
    we obtain for $n_0 \ge 2$,
    \begin{figure}[H]
        \centering
        \setlength{\belowdisplayskip}{0pt}
        \setlength{\belowdisplayshortskip}{0pt}
        \tikzset{
            quartic axes/.style={y=.38cm, baseline=0pt},
            level guide/.style={draw=myFont!45!myPage, dash pattern=on 1.8pt off 1.5pt, thin},
            hop/.style={line width=.8pt, line join=round, mark=*, mark size=1pt},
            resolvent/.style={font=\scriptsize, text=myFont, inner sep=0pt},
            rising/.style={myBlue}, falling/.style={myPurple}
        }
        \newcommand{\quarticPanel}[4]{
            \begin{tikzpicture}[quartic axes, x=#1]
                \foreach \k in {-2,-1,0,1,2}
                    \draw[level guide] (-1,\k) -- (1,\k);
                \draw[hop,#2] plot coordinates {#3};
                #4
            \end{tikzpicture}%
        }
        \newcommand{\quarticLoop}[3]{
            \quarticPanel{.50cm}{#2}{(-.91,0) (0,#1) (.91,0)}{%
                \node[resolvent, yshift={#1*6pt}] at (0,#1) {$#3$};
            }%
        }
        \newcommand{\quarticChain}[2]{%
            \quarticPanel{.83cm}{#2}{(-.91,0) (-.455,#1) (0,{2*#1}) (.455,#1) (.91,0)}{%
                \foreach \x/\k in {-.85/1,0/2,.85/1}
                    \node[resolvent, yshift={#1*6pt}] at (\x,{#1*\k}) {$R(0)$};
            }%
        }
        \begin{equation}\label{eq:ground-quartic-coefficient}
            \begin{array}[t]{@{}r@{\,}*{6}{c@{\,}c@{\,}}}
                \dfrac{\widetilde{E}_0^{(4)}(0)}{24J^4}
                &=\biggl(&\dfrac{n_0+1}{\Delta_{1}}
                &+&\dfrac{n_0}{\Delta_{-1}}
                &\biggr)\!\biggl(&\dfrac{n_0+1}{\Delta_{1}^2}
                &+&\dfrac{n_0}{\Delta_{-1}^2}
                &\biggr)\; -&\dfrac{(n_0+1)(n_0+2)}{\Delta_{1}^2\Delta_{2}}
                &-&\dfrac{n_0(n_0-1)}{\Delta_{-1}^2\Delta_{-2}}. \\[8pt]
                \begin{tikzpicture}[quartic axes]
                    \foreach \k/\occupation in {2/{n_0+2},1/{n_0+1},0/{n_0},-1/{n_0-1},-2/{n_0-2}}
                        \node[anchor=west, inner sep=0pt, font=\scriptsize] at (0,\k) {$\occupation$};
                \end{tikzpicture}
                &&\quarticLoop{1}{rising}{R(0)}
                &&\quarticLoop{-1}{falling}{R(0)}
                &&\quarticLoop{1}{rising}{R(0)^2}
                &&\quarticLoop{-1}{falling}{R(0)^2}
                &&\quarticChain{1}{rising}
                &&\quarticChain{-1}{falling}
            \end{array}
        \end{equation}
        \caption{Occupation paths for $\widetilde E_0^{(4)}(0)$.}
        \label{fig:ground-quartic-paths}
    \end{figure}
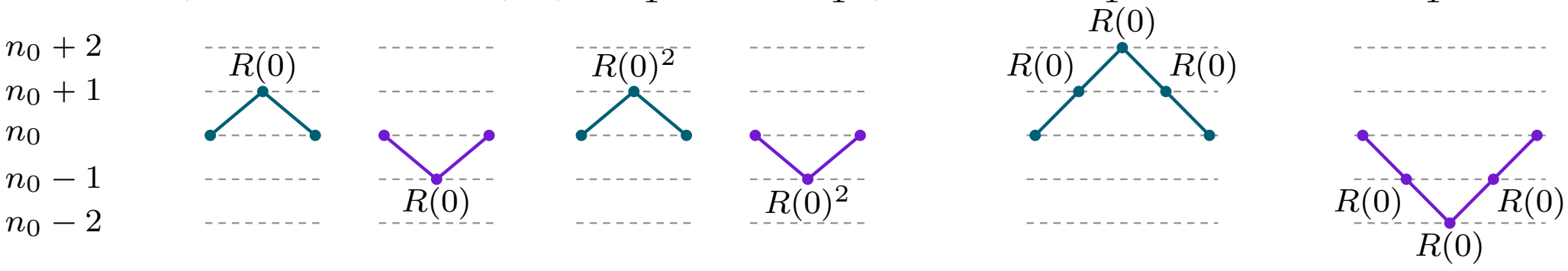
    By \eqref{eq:ground-atomic-gaps}, $\Delta_{\pm2}=2\Delta_{\pm1}+1$ whenever $n_0\pm2\geq0$. For $\mu<J$, we have $n_0=0$, so \eqref{eq:ground-quartic-coefficient} becomes
    \begin{align*}
        \frac{\widetilde{E}_0^{(4)}(0)}{24J^4}
        =\frac{1}{\Delta_{1}^3}-\frac{2}{\Delta_{1}^2\Delta_{2}}
        =\frac{\Delta_2-2\Delta_1}{\Delta_1^3\Delta_2}
        =\frac{1}{\Delta_{1}^3\Delta_{2}}
        >0.
    \end{align*}
    For $\mu>J$, we have $\Delta_{1}+\Delta_{-1}=1$ by \eqref{eq:ground-atomic-gaps}. When $n_0=1$, \eqref{eq:ground-quartic-coefficient} becomes
    \begin{align*}
        \frac{\widetilde{E}_0^{(4)}(0)}{24J^4}
        &=\prth{\frac{2}{\Delta_{1}}+\frac{1}{\Delta_{-1}}}
          \prth{\frac{2}{\Delta_{1}^2}+\frac{1}{\Delta_{-1}^2}}
          -\frac{6}{\Delta_{1}^2\Delta_{2}}
        =\frac{4\Delta_{2}-6\Delta_{1}}{\Delta_{1}^3\Delta_{2}}
          +\frac{2(\Delta_{1}+\Delta_{-1})}{\Delta_{1}^2\Delta_{-1}^2}
          +\frac{1}{\Delta_{-1}^3}\\
        &=\frac{2(\Delta_{1}+2)}{\Delta_{1}^3\Delta_{2}}
          +\frac{2}{\Delta_{1}^2\Delta_{-1}^2}
          +\frac{1}{\Delta_{-1}^3}>0.
    \end{align*}
    For $n_0\geq2$, \eqref{eq:ground-quartic-coefficient} gives
    \begin{align*}
        \frac{\widetilde{E}_0^{(4)}(0)}{24J^4}
        ={}&\prth{\frac{(n_0+1)^2}{\Delta_{1}^3}
            -\frac{(n_0+1)(n_0+2)}{\Delta_{1}^2(2\Delta_{1}+1)}}
            +\prth{\frac{n_0^2}{\Delta_{-1}^3}
            -\frac{n_0(n_0-1)}{\Delta_{-1}^2(2\Delta_{-1}+1)}}\\
            &+n_0(n_0+1)\prth{\frac{1}{\Delta_{1}\Delta_{-1}^2}
            +\frac{1}{\Delta_{1}^2\Delta_{-1}}}\\
        ={}&\frac{(n_0+1)[(n_0+1)(2\Delta_{1}+1)-(n_0+2)\Delta_{1}]}{\Delta_{1}^3(2\Delta_{1}+1)}
            +\frac{n_0[n_0(2\Delta_{-1}+1)-(n_0-1)\Delta_{-1}]}
              {\Delta_{-1}^3(2\Delta_{-1}+1)}\\
            &+\frac{n_0(n_0+1)(\Delta_{1}+\Delta_{-1})}{\Delta_{1}^2\Delta_{-1}^2}\\
        ={}&\frac{(n_0+1)[n_0\Delta_{1}+n_0+1]}{\Delta_{1}^3(2\Delta_{1}+1)}
            +\frac{n_0[(n_0+1)\Delta_{-1}+n_0]}{\Delta_{-1}^3(2\Delta_{-1}+1)}
            +\frac{n_0(n_0+1)}{\Delta_{1}^2\Delta_{-1}^2}>0.
    \end{align*}

\subproof{local uniformity of the cubic expansion.}

    Since $\widetilde h(\alpha)$ is polynomial in $(J,\ \mu,\ \alpha)$ on $\mcD(\mcN^2)$ and $V(n_0)$ is simple and isolated by \eqref{eq:ground-atomic-gaps}, the ground energy and its Riesz projection are jointly analytic near $(J,\ \mu,\ 0)$ by the contour argument of \cite[Chapter~VII, \S1.3, proof of Theorem~1.7]{KatoPerturbation}.

    By evenness of $\widetilde E_0$ and \eqref{eq:ground-hellmann-feynman}, $m_0$ extends to an odd function with $m_0^{(3)}(\alpha)=-\widetilde E_0^{(4)}(\alpha)/(2J)$ and
    \begin{align*}
        \frac{m_0'(0)\alpha-m_0(\alpha)}{\alpha^3}
        =\frac{1}{4J}\int_0^1(1-t)^2\widetilde E_0^{(4)}(t\alpha)\,\mathrm{d}t.
    \end{align*}
    On a compact neighborhood of the chosen parameters, joint continuity gives $\widetilde E_0^{(4)}(t\alpha)\to\widetilde E_0^{(4)}(0)$ uniformly in $(J,\ \mu)$ and $t\in[0,1]$, proving the locally uniform limit \eqref{eq:ground-fourth-expansion}.
\end{proof}

\subsection{Strict monotonicity of the susceptibility}\label{sec:ground-correlation}

    Ginibre's framework \cite{Ginibre1970} relates correlation inequalities to positivity on a doubled space. In Miyao's quantum formulation, the one-site case gives the non-strict form of the bound below \cite[Theorem~6.3 and Remark~6.4]{MiyaoGriffiths} in the zero temperature limit. We present a self-contained proof of the strict inequality directly at zero temperature. This result is used in Lemma~\ref{lem:ground-susceptibility-decay} to prove that the susceptibility is strictly decreasing.
    \begin{proposition}[Strict correlation inequality]\label{prop:ground-correlation}
        Let $\alpha>0,\ t\geq0$,
        \begin{align}\label{eq:ground-correlation}
            C_t(\alpha)\coloneq
            \scp{a^*\widetilde{\varphi}_0(\alpha)}{e^{-t(\widetilde{h}(\alpha)-\widetilde{E}_0(\alpha))}a\widetilde{\varphi}_0(\alpha)}
            <m_0(\alpha)^2.
        \end{align}
    \end{proposition}
\begin{proof}\prooflabel{proof:ground-correlation}{Proposition~\ref*{prop:ground-correlation}}
    Below, we omit the $\alpha$ dependencies. On $\ell^2\otimes\ell^2$, introduce
    \begin{align}
        &a_1\coloneq a\otimes1,\qquad a_2\coloneq1\otimes a,\notag\\
        &\mathbb H\coloneq \widetilde{h}\otimes1+1\otimes \widetilde{h},\qquad 
        \mathbb K\coloneq\mathbb H-2\widetilde{E}_0,\label{eq:H-doubled}\\
        &\Psi\coloneq\widetilde{\varphi}_0^{\ \otimes 2}.\notag
    \end{align}
    Then $\mathbb K\geq0$ and, by simplicity of the ground state in Proposition~\ref{item:ground-linear-positivity}, $\ker\mathbb K = \text{span}(\Psi)$. Set
    \begin{align}
        b\coloneq\frac{a_1+a_2}{\sqrt2},
        \qquad
        c\coloneq-i\,\frac{a_1-a_2}{\sqrt2}, \label{eq:def-c}
    \end{align}
    satisfying the two-mode canonical commutation relations, with shared vacuum $\ket{0}^{\otimes 2}$. We shall prove
    \begin{align}\label{eq:ground-centered-correlation}
        m_0^2-C_t(\alpha)
        =\scp{c^*\Psi}{e^{-t\mathbb K}c\Psi}>0,
        \qquad 0\leq t<\infty.
    \end{align}

\subproof{two mode occupations.}

    The two mode occupation basis is
    \begin{align}
        \ket{n, m}
        \coloneq\frac{(b^*)^n(c^*)^m}{\sqrt{n!\,m!}}\ket{0}^{\otimes 2},\qquad \text{$n,m\in\mbN$}. \label{eq:two-mode-occupation}
    \end{align}
    Put
    \begin{align*}
        &\mcN_b\coloneq b^*b,\qquad \mcN_c\coloneq c^*c,\qquad \mcN_1\coloneq\mcN\otimes1,\qquad \mcN_2\coloneq1\otimes\mcN,\\
        &\mcN_{tot}\coloneq \mcN_b+\mcN_c = \mcN_1 + \mcN_2.
    \end{align*}
    The inverse transformation is
    \begin{align*}
        &a_1=\frac{b+ic}{\sqrt2},\qquad a_2=\frac{b-ic}{\sqrt2},\notag\\
        &\mcN_1
            =\frac12(b^*-ic^*)(b+ic)
            =\frac12\prth{\mcN_{tot}+i(b^*c-c^*b)},\\
        &\mcN_2
            =\frac12(b^*+ic^*)(b-ic)
            =\frac12\prth{\mcN_{tot}-i(b^*c-c^*b)}.
    \end{align*}
    Thus
    \begin{align*}
        \mcN_1^2+\mcN_2^2
            &=\frac12\prth{\mcN_{tot}^2-(b^*c-c^*b)^2} \\
            &= \frac12\prth{\mcN_b^2+\mcN_c^2+2\mcN_b\mcN_c-\prth{{b^*}^2c^2+{c^*}^2b^2
          -\mcN_b(\mcN_c+1)-\mcN_c(\mcN_b+1)}}\\
            &=\frac12\prth{\mcN_b^2+\mcN_c^2+4\mcN_b\mcN_c+\mcN_b+\mcN_c-{b^*}^2c^2-{c^*}^2b^2}.
    \end{align*}
    Combining this with \eqref{eq:widetilde-h}, \eqref{eq:H-doubled},
    \begin{align}
        \mathbb H
            &= V(\mcN_1)+V(\mcN_2)-J\alpha(a_1+a_1^*+a_2+a_2^*)+2J\alpha^2 \notag\\
            &= \frac12\prth{\mcN_1^2 + \mcN_2^2}+\prth{J-\mu-\frac12}\mcN_{tot}
                -\sqrt2\,J\alpha(b+b^*)+2J\alpha^2 \notag\\
            &= \frac14\prth{\mcN_b^2 + \mcN_c^2} + \mcN_b\mcN_c +\prth{J-\mu-\frac14}\mcN_{tot}
                -\frac14\prth{{b^*}^2c^2+{c^*}^2b^2}
                -\sqrt2\,J\alpha(b+b^*)+2J\alpha^2.\label{eq:ground-rotated-hamiltonian-zero}
    \end{align}
    We notice that all off-diagonal matrix elements are nonpositive. Moreover
    \begin{align*}
        \frac12\mcN_{tot}^2\leq\mcN_1^2+\mcN_2^2\leq \mcN_{tot}^2.
    \end{align*}
    Thus the form domain of $\mathbb K$ is $\mcD(\mcN_{tot})$, which is stable under coefficientwise absolute values in the basis \eqref{eq:two-mode-occupation}. The off-diagonal signs in \eqref{eq:ground-rotated-hamiltonian-zero} give
    \begin{align}\label{eq:ground-modulus-form}
        \norm{\mathbb K^{1/2}\abs{u}}_{\ell^2\otimes\ell^2}^2\leq\norm{\mathbb K^{1/2}u}_{\ell^2\otimes\ell^2}^2,
        \qquad u\in\mcD(\mcN_{tot}).
    \end{align}
    Applying this to $\Psi$, we conclude that $\abs{\Psi}\in\ker\mbK$. Simplicity and the positive vacuum coefficient $\braket{0,0|\Psi}=\braket{0|\widetilde{\varphi}_0}^{2}>0$ imply that $\Psi = \abs{\Psi}$.

\subproof{positivity preservation.}
    Let $0\le v\in\ell^2\otimes\ell^2$ in the basis \eqref{eq:two-mode-occupation}, let $\tau>0$, and set $w\coloneq(1+\tau\mathbb K)^{-1}v$. For $u\in\mcD(\mcN_{tot})$, set
    \begin{align*}
        F_\tau(u)\coloneq\norm{u}_{\ell^2\otimes\ell^2}^2
        +\tau\norm{\mathbb K^{1/2}u}_{\ell^2\otimes\ell^2}^2-2\Re\scp{v}{u}.
    \end{align*}
    Writing $u=w+(u-w)$ in both squared norms gives
    \begin{align*}
        F_\tau(u)-F_\tau(w)
        &=\norm{u-w}_{\ell^2\otimes\ell^2}^2
          +\tau\norm{\mathbb K^{1/2}(u-w)}_{\ell^2\otimes\ell^2}^2\\
        &\quad+2\Re\scp{w-v}{u-w}
          +2\tau\Re\scp{\mathbb K^{1/2}w}{\mathbb K^{1/2}(u-w)} \\
        &= \norm{u-w}_{\ell^2\otimes\ell^2}^2
          +\tau\norm{\mathbb K^{1/2}(u-w)}_{\ell^2\otimes\ell^2}^2
          + 2\Re\scp{w+\tau\mathbb K w-v}{u-w}\\
        &= \norm{u-w}_{\ell^2\otimes\ell^2}^2
        +\tau\norm{\mathbb K^{1/2}(u-w)}_{\ell^2\otimes\ell^2}^2.
    \end{align*}
    Thus $w$ is the unique minimizer. Since $v\geq0$, we have $\Re\scp{v}{w}\leq\scp{v}{\abs{w}}$. Together with \eqref{eq:ground-modulus-form} this gives $F_\tau(\abs{w})\leq F_\tau(w)$, hence $w=\abs{w}$. The resolvent therefore preserves coefficientwise nonnegativity. The same follows for the semigroup since for every $t\geq0$ and $u\in\ell^2\otimes\ell^2$, the spectral theorem gives
    \begin{align*}
        e^{-t\mathbb K}u
        =\lim\limits_{j\to\infty}\prth{1+\frac{t}{j}\mathbb K}^{-j}u,
        \qquad\text{in }\ell^2\otimes\ell^2.
    \end{align*}
    Since $\Psi\geq0$ and $\Psi\in\mcD(\mcN_{tot})$, both $c\Psi$ and $c^*\Psi$ are nonnegative vectors in $\ell^2\otimes\ell^2$. By \eqref{eq:H-doubled}
    \begin{align*}
        e^{-t\mathbb K} = e^{-t(\widetilde h-\widetilde E_0)}\otimes e^{-t(\widetilde h-\widetilde E_0)}.
    \end{align*}
    Using the definitions of $C_t(\alpha)$ in \eqref{eq:ground-correlation} and $m_0$ in \eqref{eq:chi0} gives
    \begin{align*}
        &\scp{a_i^*\Psi}{e^{-t\mathbb K}a_i\Psi}=C_t(\alpha),
          \qquad i\in\{1,2\},\\
        &\scp{a_i^*\Psi}{e^{-t\mathbb K}a_j\Psi}=m_0^2,
          \qquad i,j\in\{1,2\},\ i\neq j.
    \end{align*}
    Thus by \eqref{eq:def-c},
    \begin{align}
        0 \le \scp{c^*\Psi}{e^{-t\mathbb K}c\Psi}
            =-\frac12\scp{(a_1^*-a_2^*)\Psi}{e^{-t\mathbb K}(a_1-a_2)\Psi}
            =m_0^2-C_t(\alpha). \label{eq:positivity-psi}
    \end{align}

\subproof{strictness.}
    For $u\in\ell^2\otimes\ell^2$ and $n,m\in\mbN$, denote its coefficients in the basis \eqref{eq:two-mode-occupation} by
    \begin{align*}
        (u)_{n,m}\coloneq\braket{n,m|u}.
    \end{align*}
    Write $d_{n,m}\coloneq\braket{n,m|\mathbb K|n,m}$. By \eqref{eq:ground-rotated-hamiltonian-zero},
    \begin{align}
        &0=(\mathbb K\Psi)_{1,0}
        =d_{1,0}\Psi_{1,0}-\sqrt{2}\,J\alpha\Psi_{0,0}-2J\alpha\Psi_{2,0},\label{eq:ground-component-1-0}\\
        &0=(\mathbb K\Psi)_{2,0}
        =d_{2,0}\Psi_{2,0}-2J\alpha\Psi_{1,0}-\sqrt{6}\,J\alpha\Psi_{3,0}
          -\frac12\Psi_{0,2},\label{eq:ground-component-2-0}\\
        &0=(\mathbb K\Psi)_{0,2}
        =d_{0,2}\Psi_{0,2}-\sqrt{2}\,J\alpha\Psi_{1,2}-\frac12\Psi_{2,0}.\label{eq:ground-component-0-2}
    \end{align}
    $\Psi\geq0,\ J\alpha>0, \Psi_{0,0}=\braket{0|\widetilde{\varphi}_0(\alpha)}^2>0$ so \eqref{eq:ground-component-1-0} gives $\Psi_{1,0}>0$. Then \eqref{eq:ground-component-2-0} gives $\Psi_{2,0}>0$, and \eqref{eq:ground-component-0-2} gives $\Psi_{0,2}>0$.

    Using $(c^*\Psi)_{0,1}=\Psi_{0,0},\ (c\Psi)_{0,1}=\sqrt2\,\Psi_{0,2}$, positivity preservation now yields
    \begin{align*}
        \scp{c^*\Psi}{e^{-t\mathbb K}c\Psi}
        &\geq\sqrt2\,\Psi_{0,0}\Psi_{0,2}\,
          \braket{0,1|e^{-t\mathbb K}|0,1}>0.
    \end{align*}
    The last inequality follows from
    \begin{align*}
        \braket{0,1|e^{-t\mathbb K}|0,1}=\norm{e^{-t\mathbb K/2}\ket{0,1}}_{\ell^2\otimes\ell^2}^2>0
    \end{align*}
    by the spectral theorem. With \eqref{eq:positivity-psi}, this proves \eqref{eq:ground-centered-correlation}.
\end{proof}
Recalling \eqref{eq:resolvent}, the lemma below links the derivative of the susceptibility to the correlation estimated in \eqref{eq:ground-correlation}.
\begin{lem}[Strict decay of the susceptibility]\label{lem:ground-susceptibility-decay}
    Let $\alpha>0$,
    \begin{align}\label{eq:ground-ratio-decrease}
        \chi_0'(\alpha)
            =\frac{4J}{\alpha}\scp{\widetilde{\varphi}_0(\alpha)}{aR(\alpha)a\widetilde{\varphi}_0(\alpha)}
            =\frac{4J}{\alpha} \int\limits_0^\infty\bigl(C_t(\alpha)-m_0(\alpha)^2\bigr)\,\mathrm{d}t
            < 0.
    \end{align}
\end{lem}

\begin{proof}\prooflabel{proof:ground-susceptibility-decay}{Lemma~\ref*{lem:ground-susceptibility-decay}}
\subproof{sign of the reduced-resolvent matrix element.}

    By Proposition~\ref{item:ground-linear-operator} and~\ref{item:ground-linear-positivity}, the ground eigenvalue of $\widetilde{h}(\alpha)$ is simple and isolated. Let $\Delta(\alpha)>0$ denote its spectral gap. Let $t\geq0$, recalling \eqref{eq:resolvent} and \eqref{eq:ground-correlation},
    \begin{align*}
        \abs{C_t(\alpha)-m_0(\alpha)^2}
        =\abs{\scp{a^*\widetilde{\varphi}_0(\alpha)}{e^{-t(\widetilde{h}(\alpha)-\widetilde{E}_0(\alpha))}Q(\alpha) a\widetilde{\varphi}_0(\alpha)}}
        \leq\norm{a^*\widetilde{\varphi}_0(\alpha)}_{\ell^2}\,\norm{a\widetilde{\varphi}_0(\alpha)}_{\ell^2}\,e^{-\Delta(\alpha) t}
    \end{align*}
    is integrable over $t\geq0$. The semigroup representation of $R(\alpha)$ and the strict correlation inequality \eqref{eq:ground-correlation} of Proposition~\ref{prop:ground-correlation} give
    \begin{align}\label{eq:ground-resolvent-negative}
        \scp{a^*\widetilde{\varphi}_0(\alpha)}{R(\alpha) a\widetilde{\varphi}_0(\alpha)}
        =\int\limits_0^\infty\bigl(C_t(\alpha)-m_0(\alpha)^2\bigr)\,\mathrm{d}t<0.
    \end{align}

\subproof{computing $\chi_0'(\alpha)$ with a gauge rotation.}

    By Proposition~\ref{item:ground-linear-regularity}, we can differentiate the eigenvalue equation $\prth{\widetilde h(\alpha)-\widetilde E_0(\alpha)}\widetilde{\varphi}_0(\alpha) = 0$ to obtain
    \begin{align*}
        \prth{\widetilde h(\alpha)-\widetilde E_0(\alpha)}\widetilde{\varphi}_0'(\alpha)
            = \prth{\widetilde E_0'(\alpha)-2J\alpha+J\Phi}\widetilde{\varphi}_0(\alpha).
    \end{align*}
    Since $\widetilde{\varphi}_0$ is real, $\widetilde{\varphi}_0'(\alpha)\perp\widetilde{\varphi}_0(\alpha)$ by differentiating the norm. Applying $R(\alpha)$ gives
    \begin{align*}
        \widetilde{\varphi}_0'(\alpha) = J R(\alpha) \Phi \widetilde{\varphi}_0(\alpha).
    \end{align*}
    Differentiating $m_0(\alpha) = \frac{1}{2}\braket{\widetilde{\varphi}_0(\alpha), \Phi \widetilde{\varphi}_0(\alpha)}$ yields
    \begin{align}\label{eq:ground-radial-response}
        m_0'(\alpha) 
            = J\braket{\widetilde{\varphi}_0(\alpha), \Phi R(\alpha) \Phi \widetilde{\varphi}_0(\alpha)}.
    \end{align}
    To apply \eqref{eq:ground-resolvent-negative}, our goal is to cancel the cross terms $aRa^*,\ a^*Ra$ with a gauge rotation. Let $\theta\in\mbR$,
    \begin{align*}
        e^{i\theta\mcN}\widetilde{h}(\alpha) \widetilde{\varphi}_0(\alpha)
            =\Bigl[V(\mcN)-J\alpha\bigl(e^{-i\theta}a+e^{i\theta}a^*\bigr)+J\alpha^2\Bigr] e^{i\theta\mcN}\widetilde{\varphi}_0(\alpha)
            =\widetilde E_0(\alpha)e^{i\theta\mcN}\widetilde{\varphi}_0(\alpha).
    \end{align*}
    So
    \begin{align*}
       \prth{\widetilde h(\alpha)-\widetilde E_0(\alpha)}  e^{i\theta\mathcal N}\widetilde{\varphi}_0(\alpha) 
            = J\alpha \prth{(e^{-i\theta}-1)a+(e^{i\theta}-1)a^*}e^{i\theta\mcN}\widetilde{\varphi}_0(\alpha).
    \end{align*}
    Applying $R(\alpha)$, then differentiating with respect to $\theta$, we obtain
    \begin{align*}
        i Q(\alpha)\mcN  e^{i\theta\mathcal N} \widetilde{\varphi}_0(\alpha) 
            = iJ\alpha R(\alpha)\prth{- e^{-i\theta}a + e^{i\theta}a^* + \big((e^{-i\theta}-1)a+(e^{i\theta}-1)a^*\big)\mcN} e^{i\theta\mathcal N} \widetilde{\varphi}_0(\alpha).
    \end{align*}
    Evaluating at $\theta=0$ gives
    \begin{align}\label{eq:ground-angular-projection}
        Q(\alpha)\mcN  \widetilde{\varphi}_0(\alpha) 
            = J\alpha R(\alpha)\prth{a^*-a} \widetilde{\varphi}_0(\alpha).
    \end{align}
    To relate this identity to $m_0(\alpha)$, we notice that $(a^* - a)\widetilde{\varphi}_0(\alpha) \in Q(\alpha) \ell^2$ since
    \begin{align*}
        \braket{\widetilde{\varphi}_0(\alpha), (a^* - a)\widetilde{\varphi}_0(\alpha)} = m_0(\alpha) - m_0(\alpha) = 0,
    \end{align*}
    so with \eqref{eq:ground-angular-projection},
    \begin{align}\label{eq:m0-intermediate}
        \braket{\widetilde{\varphi}_0(\alpha), (a - a^*)\mcN  \widetilde{\varphi}_0(\alpha) }
            = J\alpha \braket{\widetilde{\varphi}_0(\alpha), (a - a^*) R(\alpha)\prth{a^*-a} \widetilde{\varphi}_0(\alpha)}.
    \end{align}
    $\braket{\widetilde{\varphi}_0(\alpha),\mathcal N a\widetilde{\varphi}_0(\alpha)} = \braket{\widetilde{\varphi}_0(\alpha),a^*\mathcal N\widetilde{\varphi}_0(\alpha)}$ is real since $\widetilde{\varphi}_0(\alpha)\geq0$ so
    \begin{align*}
        \braket{\widetilde{\varphi}_0(\alpha), (a - a^*)\mcN  \widetilde{\varphi}_0(\alpha) } 
            = \braket{\widetilde{\varphi}_0(\alpha), \sbra{a, \mcN}\widetilde{\varphi}_0(\alpha)}        
            = m_0(\alpha).
    \end{align*}
    Therefore \eqref{eq:m0-intermediate} gives
    \begin{align*}
        \chi_0(\alpha) = J\braket{\widetilde{\varphi}_0(\alpha), (a - a^*) R(\alpha)\prth{a^*-a} \widetilde{\varphi}_0(\alpha)}.
    \end{align*}
    Subtracting this from \eqref{eq:ground-radial-response}, we see that cross terms cancel and diagonal terms are conjugates, giving
    \begin{align*}
        \chi_0'(\alpha)
            &=\frac{m_0'(\alpha)-\chi_0(\alpha)}{\alpha}
            =\frac{2J}{\alpha}\big(\scp{\widetilde{\varphi}_0(\alpha)}{aR(\alpha)a\widetilde{\varphi}_0(\alpha)}
                +\scp{\widetilde{\varphi}_0(\alpha)}{a^*R(\alpha)a^*\widetilde{\varphi}_0(\alpha)}\big) \\
            &=\frac{4J}{\alpha}\scp{\widetilde{\varphi}_0(\alpha)}{aR(\alpha)a\widetilde{\varphi}_0(\alpha)}.
    \end{align*}
    Combined with \eqref{eq:ground-resolvent-negative} this concludes the proof of \eqref{eq:ground-ratio-decrease}.

\end{proof}

\subsection{The nonlinear minimizer}\label{sec:ground-nonlinear-minimizer}

    The response at $\alpha = 0$ from Section~\ref{sec:ground-zero-response} and the strict decrease proved in Lemma~\ref{lem:ground-susceptibility-decay} determine the global minimum with the following criterion.

\begin{lem}[Fixed point criterion]\label{lem:positive-fixed-point}
    Let $f:(0,\infty)\to(0,\infty)$ be continuous and nondecreasing. Suppose that $x\mapsto f(x)/x$ is strictly decreasing and that $f(b)<b$ for some $b>0$. Then $f$ has a positive fixed point if and only if
    \begin{align*}
        \lim_{x\downarrow0}\frac{f(x)}{x}>1.
    \end{align*}
    When it exists, this fixed point is unique. Denote it by $p$ in that case and set $p\coloneq0$ otherwise. For every $x_0>0$, the successive iterations $x_{n+1}\coloneq f(x_n)$, $n\geq0$, converge monotonically to $p$.
\end{lem}

\begin{proof}\prooflabel{proof:positive-fixed-point}{Lemma~\ref*{lem:positive-fixed-point}}
    The ratio $f(x)/x$ is continuous, strictly decreasing, and less than one at $b$. By the intermediate value theorem it takes the value one exactly once if its limit at zero exceeds one, and never otherwise.

    Monotonicity of $f$ and the sign of $f(x)/x-1$ give
    \begin{align*}
        &0<x<p\quad\Longrightarrow\quad x<f(x)\leq p,\\
        &x>p\quad\Longrightarrow\quad p\leq f(x)<x.
    \end{align*}
    The successive iterations therefore converge monotonically. If $p>0$, their limit is at least $\min\{x_0,p\}>0$ and is a fixed point by continuity, hence equals $p$. If $p=0$, a positive limit would likewise be a fixed point, so the limit is zero.
\end{proof}

\begin{proof}[Proof of Theorem~\ref{thm:ground-uniqueness}, items~\ref{item:ground-uniqueness}--\ref{item:ground-iterations}]\prooflabel{proof:ground-main}{Theorem~\ref*{item:ground-uniqueness}--\ref*{item:ground-iterations}}
\leavevmode\par
\subproof{proof of Theorem~\ref{item:ground-uniqueness}.} \label{step:minimizer}

\ssubproof{scalar minimizer.}\label{sstep:scaler-min}
    On $(0,\infty)$, $m_0$ is positive by \eqref{eq:ground-hellmann-feynman} and has nonnegative derivative by \eqref{eq:ground-radial-response}, since $R(\alpha)\geq0$. Lemma~\ref{lem:ground-susceptibility-decay} gives $\chi_0'(\alpha)<0$. By coercivity \eqref{eq:ground-coercivity} and the mean value theorem, $\widetilde{E}_0^{\,\prime}(b)>0$ for some $b>0$, so \eqref{eq:ground-hellmann-feynman} gives $m_0(b)<b$. Thus, we may apply Lemma~\ref{lem:positive-fixed-point} to $m_0$. 
    
    Let $p$ be given by Lemma~\ref{lem:positive-fixed-point}. With the discussion \eqref{eq:chi0}, \eqref{eq:chi0-bis} and Lemma~\ref{lem:ground-zero-response}, 
    \begin{align}\label{eq:ground-minimizer-criterion}
        p>0\quad\Longleftrightarrow\quad\chi_0(0)>1.
    \end{align}
    Since $\chi_0$ is strictly decreasing, \eqref{eq:ground-hellmann-feynman} gives $\widetilde{E}_0^{\,\prime}(\alpha)=2J\alpha(1-\chi_0(\alpha))<0$ for $0<\alpha<p$ and $\widetilde{E}_0^{\,\prime}(\alpha)>0$ for $\alpha>p$. By continuity at zero from Proposition~\ref{item:ground-linear-regularity}, $p$ is the unique global minimizer of $\widetilde{E}_0$.

\ssubproof{existence.}
    By Lemma~\ref{lem:ground-reduction}, a normalized ground state $\widetilde{\varphi}$ of $\widetilde{h}(p)$ is a minimizer of $E_0$. When $p>0$, Proposition~\ref{item:ground-linear-positivity} gives a unique normalized ground state $\widetilde{\varphi}_0(p)>0$ of $\widetilde{h}(p)$. When $p=0,\ \ket{n_0}$ is a normalized nonnegative ground state of $\widetilde{h}(0)$.

\ssubproof{uniqueness.}
    Let $\varphi\in\mcD$ minimize $E_0$. Choose $\theta\in\mbR$ so that $e^{-i\theta}\alpha_\varphi \ge 0$. Lemma~\ref{lem:ground-reduction} and the gauge invariance \eqref{eq:model-gauge-action} imply that $e^{-i\theta}\alpha_\varphi$ minimizes $\widetilde{E}_0$ and that $e^{-i\theta\mcN}\varphi$ is a ground state of $\widetilde{h}(e^{-i\theta}\alpha_\varphi)$. By Step~\ref{sstep:scaler-min}, $e^{-i\theta}\alpha_\varphi=p$.

    If $p>0$, by Proposition~\ref{item:ground-linear-positivity}, $e^{-i\theta\mcN}\varphi = e^{i\gamma}\widetilde{\varphi}_0(p)$ for some $\gamma\in\mbR$, proving \eqref{eq:ground-minimizer-orbit} by setting
    \begin{align}
        \varphi_0 \coloneq \widetilde{\varphi}_0(p) > 0. \label{eq:p>0}
    \end{align}
    If $p=0$, then $\alpha_\varphi=0$ and $\varphi$ is a ground state of $\widetilde h(0)=V(\mcN)$. By \eqref{eq:ground-minimizer-criterion}, $\chi_0(0)\leq1$, so \eqref{eq:chi0-bis} excludes $\mu-J\in\mbN$. Thus $n_0$, defined in \eqref{eq:bosons-number}, is the unique minimizer of $V$ and $\varphi = e^{i\gamma}\ket{n_0}$ for some $\gamma\in\mbR$. Noticing that $e^{i\theta\mcN}$ acts as a global phase on $\ket{n_0}$, this proves \eqref{eq:ground-minimizer-orbit} by setting
    \begin{align}
        \varphi_0 \coloneq \ket{n_0}.\label{eq:p=0}
    \end{align}

\subproof{proof of Theorem~\ref{item:ground-self-consistency}.} \label{step:identification}
    By \eqref{eq:ground-hellmann-feynman} and Lemma~\ref{lem:ground-susceptibility-decay}, for $\rho>0$,
    \begin{align*}
        \frac{d}{d\rho}\widetilde{E}_0(\sqrt{\rho})=J\bigl(1-\chi_0(\sqrt{\rho})\bigr),\qquad
        \text{$\displaystyle\frac{d^2}{d\rho^2}$}\widetilde{E}_0(\sqrt{\rho})=-\frac{J}{2\sqrt{\rho}}\,\chi_0'(\sqrt{\rho})>0.
    \end{align*}
    Strict convexity is extended on $[0,\infty)$ with the continuity at $\rho=0$ from Proposition~\ref{item:ground-linear-regularity}. From Step~\ref{step:minimizer}, \eqref{eq:p>0} and \eqref{eq:p=0},
    \begin{align*}
        \alpha_0 = \syst{\braket{\widetilde{\varphi}_0(p), a \widetilde{\varphi}_0(p)} = m_0(p) = p, &\text{if } p>0,\\ \braket{n_0 \mid a \mid n_0} = 0,  &\text{if } p=0,}
    \end{align*}
    is the unique minimizer of $\widetilde{E}_0$. By Lemma~\ref{lem:ground-reduction}, $E_0(\varphi_0)= \widetilde{E}_0(\alpha_0)$. If $p=\alpha_0>0$, then with \eqref{eq:p>0},
    \begin{align*}
        \varphi_0 = \widetilde{\varphi}_0(\alpha_0),\qquad m_0(\alpha_0) = \alpha_0.
    \end{align*} 
    Otherwise $p=\alpha_0=0$ and $\mu-J\notin\mbN$, so
    \begin{align*}
        \varphi_0 = \ket{n_0} = \widetilde{\varphi}_0(0),\qquad
        m_0(0) = 0.
    \end{align*}

\subproof{proof of Theorem~\ref{item:ground-phase-transition} except \eqref{eq:occupation-decay}.}\label{step:phase-classification}
    For $\mu>0$, \eqref{eq:ground-minimizer-criterion}, Lemma~\ref{lem:ground-zero-response} and Step~\ref{step:identification} imply that if \(J>J_c(\mu)\), then \(\alpha_0>0\) and \(\varphi_0>0\). If \(J\leq J_c(\mu)\), then \(\mu-J\notin\mathbb N\) and \(\varphi_0=|n_0\rangle\).

    For $\mu\leq0,\ n_0 = 0$ and \eqref{eq:ground-zero-response} gives
    \begin{align*}
        \chi_0(0)=\frac{J}{J-\mu}\leq1.
    \end{align*}
    So \eqref{eq:ground-minimizer-criterion} and Step~\ref{step:identification} give $\varphi_0 = \ket{0}$.

\subproof{proof of \eqref{eq:occupation-decay}.}\prooflabel{proof:ground-occupation}{the occupation bound~(\ref*{eq:occupation-decay})}
    Assume $\mu>0$ and $J>J_c(\mu)$. We shall prove
    \begin{align}\label{eq:ground-tail-recurrence}
        \braket{\varphi_0,\mathds{1}_{\mcN\geq n+1}\varphi_0}
        \leq\prth{\frac{\Bigl\lceil 4\mu+2+4J\sqrt{1+4\mu}\Bigr\rceil}{n+1}}^3
        \braket{\varphi_0,\mathds{1}_{\mcN\geq n}\varphi_0}, \qquad n\in\mbN.
    \end{align}
    Since $\braket{\varphi_0,\mathds{1}_{\mcN\geq0}\varphi_0}=1$, iterating \eqref{eq:ground-tail-recurrence} gives \eqref{eq:occupation-decay}. If $n+1\leq\Bigl\lceil 4\mu+2+4J\sqrt{1+4\mu}\Bigr\rceil$, then \eqref{eq:ground-tail-recurrence} follows from $\mathds{1}_{\mcN\geq n+1}\leq\mathds{1}_{\mcN\geq n}$. Otherwise, set
    \begin{align*}
        \varphi_{>n}\coloneq\mathds{1}_{\mcN>n}\varphi_0, \qquad n\geq\Bigl\lceil 4\mu+2+4J\sqrt{1+4\mu}\Bigr\rceil.
    \end{align*}

    Computing the energy \eqref{eq:model-functional} of the coherent state \eqref{eq:coh-state} using \eqref{eq:model-coherent-moments} gives
    \begin{align}
        E_0\big(\varphi_{coh}(\sqrt{\mu})\big) = -\frac{\mu^2}{2}. \label{eq:coherent-energy}
    \end{align}
    Since $\alpha_0^2\leq\rho_0$ and $\rho_0^2\leq\norm{\mcN\varphi_0}_{\ell^2}^2$,
    \begin{align*}
        \frac12\rho_0^2-\prth{\mu+\frac12}\rho_0
        \leq E_0(\varphi_0)
        \le-\frac{\mu^2}{2}.
    \end{align*}
    Hence $(\rho_0-\mu)^2\leq\rho_0$. Solving $\rho_0-\sqrt{\rho_0}\leq\mu$ for $\sqrt{\rho_0}$ yields
    \begin{align*}
        \alpha_0\leq\sqrt{\rho_0}\leq\frac{1+\sqrt{1+4\mu}}2\leq\sqrt{1+4\mu}.
    \end{align*}
    Thus $2\alpha_0-1\leq\sqrt{1+4\mu}$ and
    \begin{equation}\label{eq:ground-tail-cutoff-bounds}
        \begin{aligned}
            &4\prth{\mu-J+\tfrac12+2J\alpha_0}\leq 4\mu+2+4J\sqrt{1+4\mu} \le n,\\
            &16J^2\alpha_0^2\leq\prth{4J\sqrt{1+4\mu}}^2
            \leq\Bigl\lceil 4\mu+2+4J\sqrt{1+4\mu}\Bigr\rceil^2\leq\Bigl\lceil 4\mu+2+4J\sqrt{1+4\mu}\Bigr\rceil^3.
        \end{aligned}
    \end{equation}
    By Step~\ref{step:phase-classification}, $\varphi_0>0$, so $\varphi_{>n}\neq0$. By its support, the normalized cutoff has density
    \begin{align*}
        \rho_{>n}\coloneq\frac{\braket{\varphi_{>n},\mcN\varphi_{>n}}}{\norm{\varphi_{>n}}_{\ell^2}^2}\geq n+1.
    \end{align*}
    Testing $\widetilde h(\alpha_0)$ on the vacuum gives $\widetilde E_0(\alpha_0)\leq J\alpha_0^2$. With \eqref{eq:lower-bound-start} at $\alpha=\alpha_0$ applied to $\varphi_{>n}/\norm{\varphi_{>n}}_{\ell^2}$, $\sqrt{\rho_{>n}}\leq\rho_{>n}$ and \eqref{eq:ground-tail-cutoff-bounds}, this gives
    \begin{align*}
        \frac{\braket{\varphi_{>n},\big(\widetilde h(\alpha_0)-\widetilde E_0(\alpha_0)\big)\varphi_{>n}}}
            {\norm{\varphi_{>n}}_{\ell^2}^2}
        &\geq\frac12{\rho_{>n}}^2-\prth{\mu-J+\frac12}\rho_{>n}-2J\alpha_0\sqrt{\rho_{>n}}\\
        &\geq\frac12{\rho_{>n}}^2-\frac n4\rho_{>n}
        = \frac{1}{4}\rho_{>n}(2 \rho_{>n} - n)
        \geq\frac14(n+1)^2.
    \end{align*}
    By Step~\ref{step:identification}, $\varphi_0=\widetilde{\varphi}_0(\alpha_0)$, so
    \begin{align*}
        \frac14(n+1)^2\norm{\varphi_{>n}}_{\ell^2}^2
        &\leq\braket{\varphi_{>n},\big(\widetilde h(\alpha_0)-\widetilde{E}_0(\alpha_0)\big)\varphi_{>n}}
        =-\braket{\varphi_{>n},\big(\widetilde h(\alpha_0)-\widetilde{E}_0(\alpha_0)\big)(\varphi_0-\varphi_{>n})}\\
        &= - \braket{\varphi_0, \mathds{1}_{\mcN >n} \widetilde{h}(\alpha_0)\mathds{1}_{\mcN \leq n} \varphi_0}
        =J\alpha_0\sqrt{n+1}\,\braket{n|\varphi_0}\braket{n+1|\varphi_0} \\
        &\leq J\alpha_0\sqrt{n+1}\,\braket{n|\varphi_0}\norm{\varphi_{>n}}_{\ell^2}.
    \end{align*}
    Dividing by $\norm{\varphi_{>n}}_{\ell^2}$ and squaring gives, by \eqref{eq:ground-tail-cutoff-bounds},
    \begin{align*}
        \braket{\varphi_0,\mathds{1}_{\mcN\geq n+1}\varphi_0}
        =\norm{\varphi_{>n}}_{\ell^2}^2
        \leq\frac{16J^2\alpha_0^2}{(n+1)^3}\abs{\braket{n|\varphi_0}}^2
        \leq\left(\frac{\Bigl\lceil 4\mu+2+4J\sqrt{1+4\mu}\Bigr\rceil}{n+1}\right)^3
        \braket{\varphi_0,\mathds{1}_{\mcN\geq n}\varphi_0}.
    \end{align*}

\subproof{proof of Theorem~\ref{item:ground-iterations}.}

    The conclusion follows from Lemma~\ref{lem:positive-fixed-point} for $m_0$, for which we verified the hypotheses in Step~\ref{step:minimizer}, and identified $p$ with $\alpha_0$ in Step~\ref{step:identification}.

\end{proof}

    \section{Phase diagram properties}\label{sec:ground-phase-properties}

\begin{lem}[Compactness under moment bounds]\label{lem:compactness}
    Let $k>0$ and $(\varphi_j)_{j\in\mbN}\subset\mcD$ such that
    \begin{align*}
        \sup_{j\in\mbN}\norm{\mcN^k\varphi_j}_{\ell^2}<\infty.
    \end{align*}
    Then there exists a subsequence, still denoted by $(\varphi_j)$, and a normalized $\varphi\in\mcD(\mcN^k)$ such that for every $\mcK$ compact on $\ell^2$,
    \begin{align*}
        \norm{\mcK(\mcN+1)^k(\varphi_j-\varphi)}_{\ell^2}\cvgto_{j\to\infty}0.
    \end{align*}
\end{lem}
\begin{proof}\prooflabel{proof:compactness}{Lemma~\ref*{lem:compactness}}

    Since $(n+1)^{2k}\leq 1+2^{2k}n^{2k}$ for every $n\in\mbN$,
    the occupation basis and $\norm{\varphi_j}_{\ell^2}=1$ give
    \begin{align*}
        \norm{(\mcN+1)^k\varphi_j}_{\ell^2}^2
        \leq 1+2^{2k}\norm{\mcN^k\varphi_j}_{\ell^2}^2.
    \end{align*}
    Thus, along a subsequence,
    \begin{align*}
        (\mcN+1)^k\varphi_j\wlim\displaylimits_{j\to\infty} u \in \ell^2.
    \end{align*}
    Set $\varphi\coloneq(\mcN+1)^{-k}u\in\mcD(\mcN^k)$. Let $\mcK$ be a compact operator on $\ell^2$. Then, strongly in $\ell^2$,
    \begin{align*}
        \mcK (\mcN+1)^k\varphi_j\cvgto_{j\to\infty} \mcK u = \mcK (\mcN+1)^k\varphi.
    \end{align*}
    Taking $\mcK\coloneq(\mcN+1)^{-k}$ gives $\varphi_j\cvgto\limits_{j\to\infty}\varphi$ in $\ell^2$, hence $\norm{\varphi}_{\ell^2}=1$.
\end{proof}

\subsection{Phase diagram limits}\label{ssec:phase-diagram-limits}

\begin{proof}[Proof of Proposition~\ref{prop:superfluid-ground-limits}]\prooflabel{proof:superfluid-ground-limits}{Proposition~\ref*{prop:superfluid-ground-limits}}
\leavevmode\par
\subproof{proof of Proposition~\ref{item:model-coherent-limit} (coherent-state limit).}
\ssubproof{coherent trial comparison.}
    \eqref{eq:coherent-energy} gives
    \begin{align}
        E_0(\varphi_0) 
            = J\norm{(a-\alpha_0)\varphi_0}_{\ell^2}^2 + \frac12\norm{\mcN\varphi_0}_{\ell^2}^2 -\left(\mu+\frac12\right)\rho_0
        \leq-\frac{\mu^2}{2}. \label{eq:coh-comparison}
    \end{align}
    Since $J>0$ and $\rho_0\leq\norm{\mcN\varphi_0}_{\ell^2}$ by Cauchy--Schwarz,
    \begin{align*}
        \norm{\mcN\varphi_0}_{\ell^2}^2
            \leq(2\mu+1)\rho_0-\mu^2
            \leq(2\mu+1)\norm{\mcN\varphi_0}_{\ell^2}.
    \end{align*}
    Completing the square in \eqref{eq:coh-comparison} and using $\norm{\mcN\varphi_0}_{\ell^2}^2\geq\rho_0^2$ gives
    \begin{align*}
        J\norm{(a-\alpha_0)\varphi_0}_{\ell^2}^2
            +\frac12\left(\rho_0-\mu-\frac12\right)^2
        \leq\frac{\mu}{2}+\frac18.
    \end{align*}
    Consequently,
    \begin{align}
        &\norm{\mcN\varphi_0}_{\ell^2}\leq2\mu+1, \label{eq:model-coherent-bounds}\\
        &\norm{(a-\alpha_0)\varphi_0}_{\ell^2}^2 \leq\frac1J\left(\frac{\mu}{2}+\frac18\right). \label{eq:model-coherent-bounds-2}
    \end{align}

\ssubproof{identifying $\varphi_{coh}(\sqrt{\mu})$ as the limit.}
    Let $J_j\to\infty$ and denote $\varphi_j \coloneq \varphi_0$ taken at $(J_j,\ \mu)$. The operators $(\mcN+1)^{-1}$ and $a(\mcN+1)^{-1}$ are compact. By \eqref{eq:model-coherent-bounds}, Lemma~\ref{lem:compactness} applies with $k=1$ and gives $\varphi \in \ell^2$ such that, along a subsequence,
    \begin{align}\label{eq:ground-moment-observables}
        \varphi_j \cvgto_{j\to\infty} \varphi, \qquad
        a\varphi_j \cvgto_{j\to\infty} a\varphi, \qquad
        \rho_{\varphi_j}=\norm{a\varphi_j}_{\ell^2}^2\cvgto_{j\to\infty}\rho_\varphi,\qquad
        \alpha_{\varphi_j}=\scp{\varphi_j}{a\varphi_j}\cvgto_{j\to\infty}\alpha_\varphi.
    \end{align}
    Passing to the limit in \eqref{eq:model-coherent-bounds-2} gives $a\varphi=\alpha_\varphi\varphi$. Nonnegativity gives
    $\alpha_\varphi\geq0$. In the occupation basis,
    \begin{align*}
        \sqrt{n+1}\,\braket{n+1|\varphi}
            =\alpha_\varphi\braket{n|\varphi},\qquad n\in\mbN.
    \end{align*}
    This recurrence and normalization determine $\varphi=\varphi_{coh}(\alpha_\varphi)$. By \eqref{eq:model-coherent-moments} and $\rho_\varphi=\alpha_\varphi^2$,
    \begin{align*}
        E_0(\varphi) = -\mu \rho_\varphi + \frac{1}{2}\rho_\varphi^2 = \frac12\norm{\mcN\varphi}_{\ell^2}^2 -\left(\mu+\frac12\right)\rho_\varphi.
    \end{align*}
    By lower semicontinuity of the weak limit, \eqref{eq:ground-moment-observables} and \eqref{eq:coh-comparison},
    \begin{align}
        E_0(\varphi) = -\mu \rho_\varphi + \frac{1}{2}\rho_\varphi^2
            \leq\liminf_{j\to\infty}
                \prth{\frac12\norm{\mcN\varphi_j}_{\ell^2}^2-\left(\mu+\frac12\right)\rho_{\varphi_j}}
            \le\liminf_{j\to\infty} E_0(\varphi_j)
            \leq-\frac{\mu^2}{2}. \label{eq:lower-semicontinuity}
    \end{align}
    Thus $(\rho_\varphi - \mu)^2 \le 0$, i.e. $\rho_\varphi=\mu$, $\alpha_\varphi=\sqrt{\mu}$, and $\varphi=\varphi_{coh}(\sqrt{\mu})$. Every sequence $J_j\to\infty$ has a subsequence with these same limits. Hence the state converges in $\ell^2$, $\alpha_0\to\sqrt{\mu}$ and $\rho_0\to\mu$. Since $\mu>0$, $\alpha_0^2/\rho_0\to1$.

\subproof{proof of Proposition~\ref{item:model-boundary-limit} (limit at the Mott boundary).}

    We consider the paths in Proposition~\ref{item:model-boundary-limit},
    \begin{align*}
        &J_j\downarrow J_c(\mu),\qquad \mu_j=\mu>0,\quad \mu\notin\mbN,\\
        &J_j\downarrow0,\qquad \mu_j=n+s_nJ_j,\quad n\in\mbN.
    \end{align*}
    Let $\varphi_j \coloneq \varphi_0$ taken at $(J_j,\ \mu_j)$. As $\mu_j>0$ for all sufficiently large $j$, by \eqref{eq:model-coherent-bounds}, Lemma~\ref{lem:compactness} applies with $k=1$ and gives the convergences to $\varphi\ge 0$ as in \eqref{eq:ground-moment-observables} along a subsequence. By lower semicontinuity of $E_0$ (as in \eqref{eq:lower-semicontinuity}), $\varphi$ minimizes $E_0$ at the limiting parameters.

\ssubproof{$\mu\notin\mbN$.}\label{sstep:prop-2b-2.1}
    Since $0<J_c(\mu)<\mu-\floor{\mu}$ by \eqref{eq:Jc-bound}, \eqref{eq:bosons-number} gives $n_0=\ceil{\mu}$ (taken at $(J_j, \mu)$) for all sufficiently large $j$. Theorem~\ref{item:ground-uniqueness} and~\ref{item:ground-phase-transition} therefore give $\varphi=\ket{\ceil{\mu}}$ for every subsequential limit. Hence $\varphi_j\to\ket{\ceil{\mu}}$ in $\ell^2$. By \eqref{eq:ground-moment-observables}, $\alpha_{\varphi_j}\to0$ and $\rho_{\varphi_j}\to\ceil{\mu}>0$, so $\alpha_{\varphi_j}^2/\rho_{\varphi_j}\to0$.

\ssubproof{$\mu_j=n+s_nJ_j$.}
    If $s_n\neq0$, then $0<\abs{s_n}J_j<1$ for large enough $j$, and the lobe equation \eqref{eq:lobes} gives
    \begin{align*}
        \frac{J_c(\mu_j)}{J_j}=
        \begin{cases}
            \dfrac{s_n(1-s_nJ_j)}{n+2-s_nJ_j}<\dfrac{s_n}{n+2}\leq1, & s_n>0,\\[4mm]
            \dfrac{-s_n(1+s_nJ_j)}{n-s_nJ_j}<\dfrac{-s_n}{n}\leq1, & s_n<0,\ n\geq1,
        \end{cases}
    \end{align*}
    the two strict inequalities reducing respectively to
    \begin{align*}
        &(n+2)(1-s_nJ_j)<n+2-s_nJ_j \iff (n+1)s_nJ_j>0,\\
        &n(1+s_nJ_j)<n-s_nJ_j \iff (n+1)s_nJ_j<0.
    \end{align*}
    If $s_n=0$, then $n\geq1$ and $J_c(n)=0$. Thus every path lies in the superfluid phase for sufficiently small $J_j>0$.

    At $(J, \mu) = (0,\ n)$ only $n$ and $n+1$ minimize $V$ in \eqref{eq:convention}. By nonnegativity, there exists $r \in \sbra{0, 1}$ such that
    \begin{align}
        \varphi=\sqrt{1-r}\ket n+\sqrt r\ket{n+1},\qquad
        \rho_\varphi=n+r,\qquad
        \alpha_\varphi=\sqrt{(n+1)r(1-r)}. \label{eq:varphi-lim-r}
    \end{align}
    For $k\in\mbN$,
    \begin{align*}
        \frac{k(k-1)}2-nk+\frac{n(n+1)}2
        =\frac{k^2-(2n+1)k+n(n+1)}2
        =\frac{(k-n)(k-n-1)}2.
    \end{align*}
    At $(J_j,\ \mu_j)$, inserting $\mu_j=n+s_nJ_j$ in \eqref{eq:model-functional} gives, for $\eta\in\mcD$,
    \begin{align*}
        E_0(\eta)+\frac{n(n+1)}2
        =\frac12\sum_{k\geq0}(k-n)(k-n-1)\abs{\braket{k|\eta}}^2
        +J_j\prth{(1-s_n)\rho_\eta-\abs{\alpha_\eta}^2}.
    \end{align*}
    The sum is nonnegative and vanishes for $\eta_p\coloneq\sqrt{1-p}\ket n+\sqrt p\ket{n+1}$, with $p\in\sbra{0, 1}$. Then
    \begin{align*}
        J_j\prth{(1-s_n)\rho_{\varphi_j}-\abs{\alpha_{\varphi_j}}^2}
        \leq E_0(\varphi_j)+\frac{n(n+1)}2
        &\leq E_0(\eta_p)+\frac{n(n+1)}2\\
        &=J_j\big((1-s_n)(n+p)-(n+1)p(1-p)\big).
    \end{align*}
    Passing to the limit by \eqref{eq:ground-moment-observables} and using \eqref{eq:varphi-lim-r}, we obtain
    \begin{align*}
        0\geq(1-s_n)(r-p)-(n+1)\big(r(1-r)-p(1-p)\big)
         =(r-p)\big((n+1)(r+p)-n-s_n\big).
    \end{align*}
    We choose $p\coloneq \frac{n+s_n}{2(n+1)}$ as in Proposition~\ref{item:model-boundary-limit} so that $\big((n+1)(r+p)-n-s_n\big) = (n+1)(r-p)$ and
    \begin{align*}
        0\geq (n+1)(r-p)^2.
    \end{align*}
    Thus $r=p$ for every subsequential limit. Hence $\varphi_j\to\sqrt{1-p}\ket n+\sqrt p\ket{n+1}$ in $\ell^2$. By \eqref{eq:ground-moment-observables}, $\rho_{\varphi_j}\to n+p$ and $\alpha_{\varphi_j}\to\sqrt{(n+1)p(1-p)}$. Since $n+p>0$ (for $n=0$, $p=s_0/2>0$), division gives the stated condensate fraction.

\subproof{proof of Proposition~\ref{item:model-low-density-limit} (low-density limit).}

    Fix $J>0$ and take $\mu_j\downarrow0$ with $\mu_j > 0$. By \eqref{eq:model-coherent-bounds}, Lemma~\ref{lem:compactness} applies with $k=1$, giving a subsequence converging in $\ell^2$. Lower semicontinuity of $E_0$ and Theorem~\ref{item:ground-phase-transition} identify the limiting ground state as $\ket0$. Hence $\varphi_0\to\ket0$, and as in \eqref{eq:ground-moment-observables}, $\alpha_0\to0$ and $\rho_0\to0$.

    To compute the condensate fraction, use $\mcN(\mcN-1)\geq0$ in \eqref{eq:model-functional} and \eqref{eq:coh-comparison}. For $\mu>0$,
    \begin{align*}
        0\leq J(\rho_0-\alpha_0^2)
        \leq E_0(\varphi_0)+\mu\rho_0
        \leq\mu\rho_0-\frac{\mu^2}{2}.
    \end{align*}
    Thus $\rho_0\geq\mu/2>0$. Dividing by $J\rho_0$ in $J(\rho_0-\alpha_0^2) \le \mu\rho_0$ gives
    \begin{align*}
        0\leq 1-\frac{\alpha_0^2}{\rho_0}\leq\frac{\mu}{J}\cvgto_{\mu\downarrow0}0.
    \end{align*}

\subproof{proof of Proposition~\ref{item:model-large-density-limit} (large-density limit).}

    Completing the square in \eqref{eq:model-functional} gives
    \begin{align}\label{eq:model-large-density-shift}
        E_0(\varphi)+\frac12\left(\mu+\tfrac12\right)^2
        =J\bigl(\rho_\varphi-\abs{\alpha_\varphi}^2\bigr)
        +\frac12\norm{\bigl(\mcN-\mu-\tfrac12\bigr)\varphi}_{\ell^2}^2,\qquad \varphi\in\mcD.
    \end{align}
    Let $k\in \mbN$ and $\mu$ large enough so that $k\le \floor{\mu+1}$. Take the normalized trial state
    \begin{align*}
        \eta\coloneq\frac{1}{\sqrt{2k+1}}\sum_{n=-k}^{k}\ket{\floor{\mu+1}+n}.
    \end{align*}
    Then $\rho_\eta=\floor{\mu+1}$, and the support of $\eta$ gives
    \begin{align}
        &\bigl\|(\mathcal N-\mu-\tfrac12)\eta\bigr\|_{\ell^2}
            \leq k+\left|\lfloor\mu+1\rfloor-\mu-\tfrac12\right|
            \leq k+\tfrac12. \label{eq:N-mu-bound}\\
        &\alpha_\eta
            =\frac{1}{2k+1}\sum_{n=1-k}^{k}\sqrt{\floor{\mu+1}+n}
            \geq\frac{2k}{2k+1}\sqrt{\floor{\mu+1}-k}. \notag
    \end{align}
    Hence
    \begin{align*}
        0\leq\rho_\eta-\alpha_\eta^2
        \leq\floor{\mu+1}-\left(\frac{2k}{2k+1}\right)^2\bigl(\floor{\mu+1}-k\bigr)
        \leq k+\floor{\mu+1}\frac{4k+1}{(2k+1)^2}
        \leq k+\frac{2\floor{\mu+1}}{2k+1}.
    \end{align*}
    By minimality of $\varphi_0$ in \eqref{eq:model-large-density-shift} and \eqref{eq:N-mu-bound},
    \begin{align}\label{eq:large-density-comparison}
        0\leq\frac{J(\rho_0-\alpha_0^2)}{\mu+\tfrac12}
             +\frac{\norm{\bigl(\mcN-\mu-\tfrac12\bigr)\varphi_0}_{\ell^2}^2}{2\mu+1}
        \leq\frac{J}{\mu+\tfrac12}\left(k+\frac{2\floor{\mu+1}}{2k+1}\right)
             +\frac{\prth{k+\frac{1}{2}}^2}{2\mu+1}.
    \end{align}
    Taking $\mu\to\infty$,
    \begin{align*}
        0\leq\limsup_{\mu\to\infty}\left(
            \frac{J(\rho_0-\alpha_0^2)}{\mu+\tfrac12}
            +\frac{\norm{\bigl(\mcN-\mu-\tfrac12\bigr)\varphi_0}_{\ell^2}^2}{2\mu+1}
        \right)\leq\frac{2J}{2k+1}.
    \end{align*}
    Taking $k\to\infty$, one has
    \begin{align}\label{eq:mu-sup-lim}
        \limsup\limits_{\mu\to\infty}\frac{J(\rho_0-\alpha_0^2)}{\mu+\tfrac12} = 0,\qquad \limsup\limits_{\mu\to\infty}\dfrac{\norm{\bigl(\mcN-\mu-\tfrac12\bigr)\varphi_0}_{\ell^2}^2}{2\mu+1} = 0.
    \end{align}
    Let $m\in\mbN$. For $\mu > m$,
    \begin{align*}
        \norm{\mathds{1}_{\mcN\leq m}\varphi_0}_{\ell^2}^2
        \leq \sum_{n=0}^m \prth{\frac{\mu+\frac{1}{2}-n}{\mu+\frac{1}{2}-m}}^2\braket{n\mid\varphi_0}^2
        \leq\frac{2\mu+1}{(\mu+\tfrac12-m)^2}
             \frac{\norm{\bigl(\mcN-\mu-\tfrac12\bigr)\varphi_0}_{\ell^2}^2}{2\mu+1}
        \cvgto_{\mu\to\infty}0.
    \end{align*}
    By density, this proves $\varphi_0\wlim_{\mu\to\infty}0$. Then, Cauchy--Schwarz gives
    \begin{align*}
        \abs{\rho_0-\mu-\tfrac12}
            = \abs{\braket{\varphi_0,\prth{\mathcal N-\mu-\tfrac12}\varphi_0}}
            \leq\norm{\bigl(\mcN-\mu-\tfrac12\bigr)\varphi_0}_{\ell^2}.
    \end{align*}
    With \eqref{eq:mu-sup-lim},
    \begin{align*}
        \frac{\rho_0}{\mu+\tfrac12}\cvgto_{\mu\to\infty}1,\qquad
        \frac{\rho_0-\alpha_0^2}{\mu+\tfrac12}\cvgto_{\mu\to\infty}0.
    \end{align*}
    Thus $\rho_0\asympsim{\mu\to\infty}\mu$, $\alpha_0\asympsim{\mu\to\infty}\sqrt{\mu}$ and $\alpha_0^2/\rho_0\to1$.
\end{proof}

\subsection{Critical exponent}\label{ssec:critical-exponent}

\begin{proof}[Proof of Theorem~\ref{item:ground-critical-exponent}]\prooflabel{proof:ground-critical-exponent}{Theorem~\ref*{item:ground-critical-exponent}}
\leavevmode\par
\subproof{Horizontal crossing.} Let $\mu>0$, $\mu\notin\mbN$. Proposition~\ref{item:model-boundary-limit} gives $\alpha_0\to0$ as $J\downarrow J_c(\mu)$.

    Step~\ref{sstep:prop-2b-2.1} yields $\epsilon > 0$ such that for every $J \in \sbra{J_c(\mu), J_c(\mu) + \epsilon}$, $n_0=\ceil{\mu}$. We also have $\floor{\mu}<\mu - J_c(\mu) <\ceil{\mu}$. Thus $\epsilon$ can be chosen small enough so that $\mu-J\notin\mbN$.

    Then $m_0(\alpha_0)=\alpha_0>0$ by Theorem~\ref{item:ground-self-consistency} and~\ref{item:ground-phase-transition}. Using Lemma~\ref{lem:ground-fourth-order}, its local uniformity result and the continuity of $\widetilde E_0^{(4)}(0)$,
    \begin{align}\label{eq:ground-critical-asymptotic}
        \frac{\chi_0(0)-1}{\alpha_0^2}
        =\frac{m_0'(0)\alpha_0-m_0(\alpha_0)}{\alpha_0^3}
        \cvgto_{J\downarrow J_c(\mu)}
        \frac{\left.\widetilde E_0^{(4)}(0)\right|_{J=J_c(\mu)}}{12J_c(\mu)}>0.
    \end{align}
    At $J=J_c(\mu)$, $\chi_0(0)=1$ by Lemma~\ref{lem:ground-zero-response}, so the first equality in \eqref{eq:ground-critical-difference} gives
    \begin{align*}
        (n_0+J_c(\mu)-\mu)(\mu-J_c(\mu)-n_0+1)=J_c(\mu)(\mu-J_c(\mu)+1).
    \end{align*}
    Using the last equality in \eqref{eq:ground-critical-difference}, taking the limit with \eqref{eq:ground-critical-asymptotic}, and applying the preceding identity gives
    \begin{align*}
        \frac{\alpha_0^2}{J-J_c(\mu)}
        & =\frac{2n_0-\mu}{(n_0+J-\mu)(\mu-J-n_0+1)}
          \frac{\alpha_0^2}{\chi_0(0)-1}\\
        &\cvgto_{J\downarrow J_c(\mu)}
          \frac{2n_0-\mu}{(n_0+J_c(\mu)-\mu)(\mu-J_c(\mu)-n_0+1)}
          \frac{12J_c(\mu)}{\left.\widetilde E_0^{(4)}(0)\right|_{J=J_c(\mu)}}\\
        &=\frac{12(2\ceil{\mu}-\mu)}
               {(1+\mu-J_c(\mu))\left.\widetilde E_0^{(4)}(0)\right|_{J=J_c(\mu)}}.
    \end{align*}
    Taking the square root gives \eqref{eq:ground-critical-equivalence}.

\subproof{transverse crossings.}
    Let $t\mapsto(J(t),\ \mu(t))$ be a $C^1$ path such that, after reversing $t$ if necessary,
    \begin{align*}
        &\mu(0)>0,\qquad \mu(0)\notin\mbN,\qquad J(0)=J_c(\mu(0)),\\
        &J(t)<J_c(\mu(t)) \qquad \text{for } t<0,\\
        &J(t)>J_c(\mu(t)) \qquad \text{for } t>0,\\
        &J'(0)-J_c'(\mu(0))\mu'(0)>0  \qquad \text{(transversality)}.
    \end{align*}
    By the same compactness and lower semicontinuity argument as in the proof of Proposition~\ref{item:model-boundary-limit}, $\alpha_0\cvgto\limits_{t\downarrow0}0$.

    As in Step~\ref{sstep:prop-2b-2.1}, $\floor{\mu(0)}<\mu(0)-J(0)<\mu(0)<\ceil{\mu(0)}$. By continuity and \eqref{eq:bosons-number}, $n_0=\ceil{\mu(0)}$ and $0<\mu(t)<n_0$ for $t$ near $0$. Set
    \begin{align*}
        g(t)\coloneq\prth{\chi_0(0)-1}_{\mid(J, \mu) = (J(t),\ \mu(t))}.
    \end{align*}
    By \eqref{eq:ground-critical-difference}, near $t=0$,
    \begin{align*}
        g(t)=\frac{\bigl(2\ceil{\mu(0)}-\mu(t)\bigr)}{\bigl(\ceil{\mu(0)}+J(t)-\mu(t)\bigr)\bigl(\mu(t)-J(t)-\ceil{\mu(0)}+1\bigr)}\bigl(J(t)-J_c(\mu(t))\bigr).
    \end{align*}
    The prefactor is positive and $C^1$ so $g(0)=0$, $g'(0)>0$ and
    \begin{align}\label{eq:ground-transverse-linear-limit}
        \frac{g(t)}{t}\cvgto_{t\downarrow0}g'(0).
    \end{align}
    Theorem~\ref{item:ground-self-consistency} and~\ref{item:ground-phase-transition} give $m_0(\alpha_0)=\alpha_0>0$ for $t>0$. Using Lemma~\ref{lem:ground-fourth-order},
    \begin{align*}
        \frac{g(t)}{\alpha_0^2}
        =\frac{m_0'(0)\alpha_0-m_0(\alpha_0)}{\alpha_0^3}
        \cvgto_{t\downarrow0}
        \frac{\left.\widetilde E_0^{(4)}(0)\right|_{(J,\ \mu)=(J(0),\ \mu(0))}}{12J(0)}>0.
    \end{align*}
    With \eqref{eq:ground-transverse-linear-limit} this gives
    \begin{align*}
        \frac{\alpha_0}{\sqrt{t}}
        = \sqrt{\frac{\alpha_0^2}{g(t)}~\frac{g(t)}{t}}
        \cvgto_{t\downarrow0}
        \left(\frac{12J(0)g'(0)}{\left.\widetilde E_0^{(4)}(0)\right|_{t=0}}\right)^{1/2}>0.
    \end{align*}
\end{proof}

    \addcontentsline{toc}{section}{References}
    \bibliography{bibliography}

\end{document}